\documentclass[11pt]{article}
\usepackage[utf8]{inputenc}
\usepackage[T1]{fontenc}
\usepackage{lmodern}
\usepackage{amsmath,amssymb,amsthm,mathtools}
\usepackage[margin=1in]{geometry}
\usepackage[round,authoryear]{natbib}
\usepackage{booktabs,array,enumitem,microtype,xcolor,multirow}
\usepackage{caption}
\usepackage{algorithm}
\usepackage{algpseudocode}
\usepackage{setspace}
\usepackage{url}\usepackage[colorlinks=true,linkcolor=blue!50!black,citecolor=blue!50!black,urlcolor=blue!50!black]{hyperref}
\newtheorem{theorem}{Theorem}
\newtheorem{proposition}{Proposition}
\newtheorem{lemma}{Lemma}
\newtheorem{corollary}{Corollary}
\theoremstyle{remark}
\newtheorem{remark}{Remark}

\newcommand{\R}{\mathbb{R}}
\newcommand{\N}{\mathrm{N}}
\newcommand{\Ga}{\mathrm{Gamma}}
\newcommand{\GIG}{\mathrm{GIG}}
\newcommand{\rank}{\operatorname{rank}}
\newcommand{\tr}{\operatorname{tr}}
\newcommand{\diag}{\operatorname{diag}}
\newcommand{\Var}{\operatorname{Var}}
\newcommand{\E}{\mathrm{E}}
\newcommand{\norm}[1]{\lVert #1\rVert}
\newcommand{\Deta}{D_\eta}
\newcommand{\pe}{\preceq}
\newcommand{\ind}{\stackrel{\text{ind}}{\sim}}
\newcommand{\iid}{\stackrel{\text{iid}}{\sim}}
\newcommand{\cB}{\mathcal B}
\newcommand{\cD}{\mathcal D}
\newcommand{\cZ}{\mathcal Z}

\title{Geometric ergodicity of the Gibbs sampler for linear mixed models with heavy-tailed errors and random effects}
\author{Rolando de la Cruz\thanks{Faculty of Engineering and Sciences, Universidad Adolfo Ib\'a\~nez, Santiago, Chile; Data Observatory Foundation, Santiago, Chile; Millennium Nucleus for Social Data Science (SODAS), Santiago, Chile. Corresponding author: \texttt{rolando.delacruz@uai.cl}}
\and Nathalie Humeniy\thanks{Departamento de Estad\'istica, Pontificia Universidad Cat\'olica de Chile, Santiago, Chile. \texttt{nathy.humeniy@gmail.com}}}
\date{}

\begin{document}
\maketitle

\begin{abstract}
\noindent Robust linear mixed models use scale mixtures of normals to accommodate outlying observations and subjects. We establish sufficient conditions for geometric ergodicity of a three-block Gibbs sampler with heavy-tailed errors and random effects and unknown variance components. The results allow several random-effect components, rank-deficient designs, shared latent weights and tail parameters on finite grids. The error conditions hold for Student-$t$ distributions with any degrees of freedom and for slash distributions. For linear regression with independent normal and gamma priors, the sampler is uniformly ergodic whenever the error mixing laws have a finite moment of order one half. Combined with posterior moment bounds, the convergence results justify batch-means Monte Carlo standard errors. Simulations assess their finite-run coverage and inference under contamination, and two longitudinal applications illustrate the results.
\end{abstract}


\section{Introduction}\label{sec:intro}

Linear mixed models in which the normal distribution is replaced by a scale mixture of normals, such as the Student-$t$ or slash laws, are a widely used robust alternative to the Gaussian model for longitudinal and clustered data \citep{Lange1989,Pinheiro2001,Rosa2003,Lachos2010}. Outlying observations within a subject are accommodated by heavy-tailed errors, and outlying subjects by heavy-tailed random effects; since contamination may be present at either level, it is natural to allow heavy tails at both. In a Bayesian analysis each error and each random-effect vector is normal given a latent precision weight, and with conditionally conjugate priors the posterior is explored by a Gibbs sampler with three blocks: the precision parameters; the latent weights of the errors and of the random effects, together with their tail parameters when these are unknown; and the regression coefficients with the random effects. The sampler is easy to implement, and its output is routinely summarized by posterior means with Monte Carlo standard errors.

Geometric ergodicity of the chain, together with a moment condition, yields a Markov chain central limit theorem and consistent estimators of the asymptotic covariance, and thereby justifies these standard errors \citep{Jones2004,vats:fleg:jone:2019}. For block Gibbs samplers in linear mixed models with normal errors and normal random effects, and in generalized linear mixed models, geometric ergodicity has been established under several priors \citep{RomanHobert2012,roma:hobe:2014,abra:hobe:2017,wang:roy:2018a,wang:roy:2018b,rao:roy:2021}. For linear regression with heavy-tailed errors and no random effects the question has been studied in detail, under improper and proper priors \citep{RoyHobert2010,hobe:jung:khar:qin:2018,back:hobe:2020,back:hobe:jung:khar:2021,hamu:2024}. For linear mixed models with normal errors and heavy-tailed random effects, \citet{delacruz:humeniy:2026} and \citet{delacruz:humeniy:2026b} gave conditions on the shapes of the gamma priors, on the random-effect laws and on the design, for one or several random-effect components, rank-deficient designs and tail parameters with priors on finite grids.

When both levels have heavy tails, the error weights interact with the random effects in two ways: a heavily downweighted observation carries little information about the random effects of its subject, and the precision of the errors enters the conditional laws from which the error weights are drawn. For two-level hierarchical models with heavy-tailed distributions at both levels and known variances, \citet{papa:robe:2008} showed how the relative tails of the two levels determine the convergence of centred and non-centred Gibbs samplers. To our knowledge no convergence result covers the linear mixed model with heavy-tailed errors and heavy-tailed random effects in which the variance components are also sampled, although this model is widely fitted in practice.

This paper treats that case. Theorem~\ref{thm:main} gives conditions for geometric ergodicity of the three-block sampler with heavy-tailed errors and heavy-tailed random effects. It allows several random-effect components, rank-deficient designs, unknown tail parameters on finite grids, and latent weights shared by the coordinates of a random-effect vector, as in multivariate Student-$t$ random effects. The error laws enter through moment conditions and one inequality on the conditional laws of the error weights, \ref{H3} of Theorem~\ref{thm:main}; it holds for Student-$t$ errors with any degrees of freedom, Cauchy errors included, for slash errors with any tail parameter, and for contaminated normal, normal-generalized inverse Gaussian and variance-gamma errors, the last with shape larger than one half. No condition on the rank of the fixed-effects design and no lower bound on the number of observations per subject is imposed. Under conditions on the shapes of the gamma priors, Corollary~\ref{cor:families} gives geometric ergodicity for these error laws combined with the usual random-effect families: for any design when each random effect has its own weight, by a rescaling argument; for multivariate Student-$t$ and slash random effects with subject-specific designs; and, when the random-effects design has full column rank, for multivariate random effects whose coordinates have different unknown scales. 

Throughout, the errors and the random effects have separate weights; models in which one weight is shared by the errors and the random effects of a subject, such as the multivariate Student-$t$ model of \citet{Pinheiro2001}, are not covered. For linear regression with heavy-tailed errors and independent normal and gamma priors on the coefficients and the precision, a direct minorization argument shows that the sampler is uniformly ergodic, for two scan orders and with the tail parameter possibly unknown, whenever the mixing laws have a finite moment of order one half (Proposition~\ref{prop:uniform}); we compare this result with those available for that model. The argument does not extend to the random effects (Section~\ref{sec:regression}), and for the mixed model we use a drift function.

The proof of Theorem~\ref{thm:main} uses a fractional drift function with terms for the random effects, the residuals and the weighted residual sum of squares. The argument rests on two observations. First, the conditional variance of a residual is at most $(\lambda_e\omega_j)^{-1}$, and the error precision $\lambda_e$ cancels against the tilt of the weight $\omega_j$, so that the residuals behave like random effects in a direction where the design carries no information. Second, the null space of the weighted design $\Omega^{1/2}Z$ does not depend on the error weights, so that the part of the argument that involves the null space is unchanged, while the remaining part is controlled uniformly in the weights through the bound of \citet{Stewart1989} on scaled projections. The fractional exponent is needed in this argument: with squared residuals it would require more than two degrees of freedom for Student-$t$ errors (Remark~\ref{rem:c}).

We examine two practical aspects numerically. The first is the reliability of the Monte Carlo standard errors that the results justify. In a simulation study (Section~\ref{sec:sim-mcse}) with Cauchy, Student-$t$ and normal errors, including designs with two observations per subject and a rank-deficient design with shared weights, the coverage of $95\%$ batch-means intervals and joint regions for posterior means lies between $0.89$ and $0.99$, while the scale parameters mix slowly, most markedly with two observations per subject and Cauchy errors. The second is the effect of the heavy-tailed models on inference for the fixed effects: in a second simulation (Section~\ref{sec:sim-robust}) they reduced the root mean squared error of the fixed-effect estimates under outlying observations and outlying subjects, with similar precision in the scenario without outliers. Two applications (Section~\ref{sec:app}) illustrate the analysis, one with bivariate Student-$t$ random intercepts and slopes sharing a weight, the other with random intercepts with group-specific scales, both with Student-$t$ errors.

Section~\ref{sec:model} describes the model and the sampler, Section~\ref{sec:results} states the results and Section~\ref{sec:proofs} proves them. Sections~\ref{sec:sim} and~\ref{sec:app} contain the simulation study and the applications, and Section~\ref{sec:disc} discusses extensions. Appendix~\ref{app:topology} proves the topological properties of the chain and Appendix~\ref{app:code} describes the verification of the implementation.

\section{Model and Gibbs sampler}\label{sec:model}

\subsection{Model}
Let $y\in\R^N$ be the response, $X$ an $N\times p$ fixed-effects design and $Z=(Z_1\ \cdots\ Z_K)$ an $N\times q$ random-effects design, whose block $Z_k$ has $q_k$ columns. For $i=1,\dots,q$, $k(i)$ denotes the component to which coordinate $i$ of the random-effect vector $u$ belongs; each component has its own precision parameter $\lambda_k$. The coordinates of $u$ are also partitioned into \emph{weight blocks} $b\in\cB$: the coordinates of a block share one latent weight $\eta_b$. We write $b(i)$ for the block of coordinate $i$, $n_b$ for the size of block $b$ and $u_b$ for the corresponding sub-vector of $u$. A block may be a single coordinate, as for independent heavy-tailed random effects, or the vector of random coefficients of a subject, as for multivariate Student-$t$ random effects; it may contain coordinates of several components, as when the intercept and the slope of a subject have different scales and share a weight. Finally, each block belongs to a \emph{tail group} $g(b)\in\{1,\dots,G\}$, and the blocks of a group share an unknown tail parameter $d_g$ taking values in a finite set $\cD_g$. Let $x_j^T$ and $z_j^T$ be the rows of $X$ and $Z$, $W=(X\ Z)$ and $\theta=(\beta^T,u^T)^T$. We consider
\begin{align}
y_j\mid\beta,u,\lambda_e,\omega&\ind\N\big(x_j^T\beta+z_j^Tu,\,(\lambda_e\omega_j)^{-1}\big),\qquad\omega_j\mid\nu\iid G_\nu,\qquad j=1,\dots,N,\label{eq:model-a}\\
u_i\mid\lambda,\eta,d&\ind\N\big(0,\,(\lambda_{k(i)}\eta_{b(i)})^{-1}\big),\qquad\eta_b\mid d\ind H_{b,d_{g(b)}},\qquad i=1,\dots,q,\ b\in\cB,\label{eq:model-b}\\
\beta&\sim\N_p(\mu_\beta,\Sigma_\beta),\quad\lambda_e\sim\Ga(a_e,b_e),\quad\lambda_k\sim\Ga(a_k,b_k),\quad d_g\sim\pi_g,\quad\nu\sim\pi_e,\label{eq:model-c}
\end{align}
with $\beta$, $\lambda_e$, the $\lambda_k$, the $d_g$ and $\nu$ independent a priori, $\Sigma_\beta$ positive definite, all gamma shapes and rates positive, and $\pi_g$ and $\pi_e$ probabilities that charge every point of the finite sets $\cD_g$ and $\cD_e$. Here $\Ga(a,b)$ has density proportional to $x^{a-1}e^{-bx}$, and $G_\nu$, $\nu\in\cD_e$, and $H_{b,d}$, $d\in\cD_{g(b)}$, are probability laws on $\R_+=(0,\infty)$. A known tail parameter corresponds to a singleton. Given the scales and the tail parameters, each error is a scale mixture of normals, and so is each block $u_b$: for $G_\nu=\Ga(\nu/2,\nu/2)$ the errors are Student-$t$ with $\nu$ degrees of freedom, and for $H_{b,d}=\Ga(d/2,d/2)$ the vector $u_b$ is multivariate Student-$t$ with $d$ degrees of freedom and diagonal scale matrix $\diag(\lambda_{k(i)}^{-1})_{i\in b}$. The slash law corresponds to the mixing law $\mathrm{Beta}(\nu,1)$, and the contaminated normal, normal-generalized inverse Gaussian and variance-gamma laws to other choices \citep{Lange1989,Rosa2003}. Model \eqref{eq:model-a}--\eqref{eq:model-c} contains the Gaussian linear mixed model ($G_\nu$ and $H_{b,d}$ point masses at one), the models with normal errors studied by \citet{delacruz:humeniy:2026,delacruz:humeniy:2026b}, and, for $q=0$, the linear regression model with scale-mixture errors.

For a probability $H$ on $\R_+$ and $r\in\R$ let $m_r(H)=\int\eta^rH(d\eta)\in(0,\infty]$. The posterior is proper whenever $m_{1/2}(G_\nu)<\infty$ for every $\nu$: integrating the error weights, the likelihood is at most $\prod_j\int(\lambda_e\omega_j/2\pi)^{1/2}G_\nu(d\omega_j)\le(\lambda_e/2\pi)^{N/2}\max_\nu m_{1/2}(G_\nu)^N$, which is integrable against the gamma prior of $\lambda_e$, and the other priors are proper.

\subsection{Full conditionals and the sampler}
For a probability $H$ on $\R_+$, $n\ge1$ with $m_{n/2}(H)<\infty$, and $s\ge0$, define the normalizing function and the tilted law
\begin{equation}\label{eq:tilted}
\cZ^{(n)}_H(s)=\int_0^\infty\eta^{n/2}e^{-s\eta}H(d\eta),\qquad H^{(n)}_s(d\eta)=\frac{\eta^{n/2}e^{-s\eta}H(d\eta)}{\cZ^{(n)}_H(s)},
\end{equation}
and write $\E^{(n)}_s$ for the expectation under $H^{(n)}_s$. Let $\Omega=\diag(\omega_1,\dots,\omega_N)$, $r_j=y_j-w_j^T\theta$ with $w_j^T=(x_j^T,z_j^T)$, and $\Lambda_{\lambda,\eta}=\diag(\lambda_{k(i)}\eta_{b(i)})_{i=1}^q$. Collecting the factors of the joint density that involve each block of parameters gives the following full conditionals.
\begin{enumerate}[label=(\roman*),leftmargin=*]
\item Given $(\omega,\eta,\theta)$, $\lambda_e$ and the $\lambda_k$ are independent, $\lambda_e\sim\Ga\big(a_e+\frac N2,\,b_e+\frac12\sum_j\omega_jr_j^2\big)$ and $\lambda_k\sim\Ga\big(a_k+\frac{q_k}2,\,b_k+\frac12\sum_{i:k(i)=k}\eta_{b(i)}u_i^2\big)$.
\item Given $(\lambda,\theta)$, the pairs $(\nu,\omega)$ and $(d_g,\{\eta_b\}_{g(b)=g})$, $g=1,\dots,G$, are independent. With $s^e_j=\lambda_er_j^2/2$ and $s_b=\frac12\sum_{i\in b}\lambda_{k(i)}u_i^2$,
\begin{equation}\label{eq:tailpost}
\pi(\nu\mid\lambda,\theta)\propto\pi_e(\nu)\prod_{j=1}^N\cZ^{(1)}_{G_\nu}(s^e_j),\qquad \pi(d_g\mid\lambda,\theta)\propto\pi_g(d_g)\prod_{b:g(b)=g}\cZ^{(n_b)}_{H_{b,d_g}}(s_b);
\end{equation}
given $\nu$, the $\omega_j$ are independent with laws $(G_\nu)^{(1)}_{s^e_j}$, and given $d_g$, the $\eta_b$ with $g(b)=g$ are independent with laws $(H_{b,d_g})^{(n_b)}_{s_b}$.
\item Given $(\lambda,\omega,\eta)$, $\theta$ is normal with precision $P=\lambda_eW^T\Omega W+\diag(\Sigma_\beta^{-1},\Lambda_{\lambda,\eta})$ and mean $P^{-1}\{\lambda_eW^T\Omega y+((\Sigma_\beta^{-1}\mu_\beta)^T,0^T)^T\}$.
\end{enumerate}
None of these laws depends on the tail parameters except through (ii). For the Student-$t$ family $H_d=\Ga(d/2,d/2)$, $\cZ^{(n)}_{H_d}(s)=(d/2)^{d/2}\Gamma(\frac{d+n}2)\Gamma(\frac d2)^{-1}(\frac d2+s)^{-(d+n)/2}$ and $(H_d)^{(n)}_s=\Ga\big(\frac{d+n}2,\frac d2+s\big)$; for the slash family $H_\nu=\mathrm{Beta}(\nu,1)$, $(H_\nu)^{(n)}_s$ is the $\Ga(\nu+\frac n2,s)$ law truncated to $(0,1)$ for $s>0$, and the $\mathrm{Beta}(\nu+\frac n2,1)$ law for $s=0$. Since the sets of tail parameters are finite, (ii) is an exact draw.

\begin{algorithm}[t]
\caption{Block Gibbs sampler for model \eqref{eq:model-a}--\eqref{eq:model-c}.}\label{alg:gibbs}
\begin{algorithmic}[1]
\Require current state $(\omega,\eta,\theta)$
\State Draw $\lambda_e$ and $\lambda_1,\dots,\lambda_K$ independently from (i).
\State Draw $\nu$ from \eqref{eq:tailpost}, then $\omega_j\sim(G_\nu)^{(1)}_{s^e_j}$, $j=1,\dots,N$; for $g=1,\dots,G$, draw $d_g$ from \eqref{eq:tailpost}, then $\eta_b\sim(H_{b,d_g})^{(n_b)}_{s_b}$ for the blocks with $g(b)=g$.
\State Draw $\theta$ from (iii).
\end{algorithmic}
\end{algorithm}

Algorithm~\ref{alg:gibbs} simulates a Markov chain $\Phi$ on the parameters $(\lambda,\nu,\omega,d,\eta,\theta)$ whose invariant law is the posterior. The first step uses only $(\omega,\eta,\theta)$, the second only $(\lambda,\theta)$ and the third only $(\lambda,\omega,\eta)$, so $\{(\omega^{(n)},\eta^{(n)},\theta^{(n)})\}_{n\ge0}$ is itself a Markov chain, which we call the \emph{marginal chain}. Lemma~\ref{lem:topology} below shows that $\Phi$ is geometrically ergodic whenever the marginal chain is.

\section{Main results}\label{sec:results}

\subsection{Notation and standing assumptions}
For a probability $H$ on $\R_+$, $n\ge1$ with $m_{n/2}(H)<\infty$, and $c\in(0,1]$ let
\[
\kappa^{(n)}_H(c)=\limsup_{s\to\infty}\frac{\E^{(n)}_s[\eta^{-c}]}{s^c},\qquad R^{(n)}_H(c)=\frac{\Gamma(c+\frac n2)}{\Gamma(\frac n2)}\,\kappa^{(n)}_H(c).
\]
The quantity $\kappa^{(n)}_H(c)$ measures how fast $\E^{(n)}_s[\eta^{-c}]$ grows, relative to $s^c$, as the tilting parameter $s$ increases. Exponential tilting moves mass towards the lower end of the support, so when the infimum of the support is zero $\kappa^{(n)}_H(c)$ is governed by the behaviour of $H$ near zero. For the Student-$t$ family $H_d=\Ga(d/2,d/2)$ and for the slash family $H_\nu=\mathrm{Beta}(\nu,1)$ (Lemma~\ref{lem:families}),
\begin{equation}\label{eq:Rt}
R^{(n)}_{H}(c)=\frac{\Gamma(c+\frac n2)\,\Gamma(A_H-c)}{\Gamma(\frac n2)\,\Gamma(A_H)}\quad\text{for }c<A_H,\qquad A_{H_d}=\frac{d+n}2,\quad A_{H_\nu}=\nu+\frac n2,
\end{equation}
and $R^{(n)}_H(c)=\infty$ for $c\ge A_H$. For the errors we write $R_G(c)=\max_{\nu\in\cD_e}R^{(1)}_{G_\nu}(c)$, and for the blocks $R_b(c)=\max_{d\in\cD_{g(b)}}R^{(n_b)}_{H_{b,d}}(c)$.

For the design, let $r_Z=\rank(Z)$, let $\Pi_Z$ be the orthogonal projection of $\R^q$ onto the null space $\mathcal N(Z)$, and $P_Z=I-\Pi_Z$. Let $r_{-k}$ be the rank of $Z$ without its block $Z_k$ ($r_{-k}=0$ if $K=1$) and $\delta_k=q_k+r_{-k}-r_Z$; by Lemma~\ref{lem:blocklev}, $\delta_k$ is the dimension of the projection of $\mathcal N(Z)$ on the coordinates of component $k$, so that $\delta_k=0$ exactly when the columns of $\Pi_Z$ for component $k$ vanish. For blocks $b,b'$ let $F_{bb'}=\sum_{i\in b,\,j\in b'}(\Pi_Z)_{ij}^2$, and
\[
\vartheta_n(c)=\frac{\Gamma(c+\frac n2)}{\Gamma(\frac n2)(\frac n2)^c},\qquad \sigma_{b}(c)=\sum_{b'\in\cB}\frac{\vartheta_{n_{b'}}(c)}{\vartheta_{n_b}(c)}\Big(\frac{F_{b'b}}{n_b}\Big)^{c}.
\]
For blocks of size one, $\sigma_j(c)=\sum_i|(\Pi_Z)_{ij}|^{2c}$, and $\sigma_b(c)=0$ when the columns of $\Pi_Z$ for block $b$ vanish. Let $\cB_0$ be the set of blocks whose columns of $\Pi_Z$ vanish, that is, the blocks $b$ such that $v_i=0$ for every $v\in\mathcal N(Z)$ and $i\in b$. If $Z$ has full column rank, $\cB_0=\cB$.

We assume throughout:
\begin{enumerate}[label=\textup{(A\arabic*)},leftmargin=*,start=0]
\item\label{A0} For each block $b$, the laws $H_{b,d}$, $d\in\cD_{g(b)}$, are mutually absolutely continuous, with common support $\mathsf S_b$, and $m_{n_b/2}(H_{b,d})<\infty$; the laws $G_\nu$, $\nu\in\cD_e$, are mutually absolutely continuous, with common support $\mathsf S_e$, and $m_{1/2}(G_\nu)<\infty$.
\item\label{A1} Every block $b\notin\cB_0$ is contained in a single component, denoted $k(b)$.
\end{enumerate}
Assumption \ref{A1} allows a weight to be shared by coordinates with different scales only when those coordinates are not involved in the rank deficiency of $Z$. The marginal chain lives on $\mathsf X=\mathsf S_e^N\times\prod_{b}\mathsf S_b\times\R^{p+q}$. A Harris ergodic Markov chain, that is, a Harris recurrent and aperiodic chain with kernel $P$ and invariant probability $\pi$, is geometrically ergodic if there are $\rho<1$ and a function $C$ with $\norm{P^n(x,\cdot)-\pi}_{\mathrm{TV}}\le C(x)\rho^n$ for all $x$ and $n$, where $\norm{\mu}_{\mathrm{TV}}=\sup_A|\mu(A)|$; it is uniformly ergodic if $C$ can be taken constant.

\subsection{Geometric ergodicity}

\begin{theorem}\label{thm:main}
Assume \ref{A0}, \ref{A1} and
\begin{enumerate}[label=\textup{(C\arabic*)},leftmargin=*]
\item\label{C1} $2a_e+N-2>r_Z$;
\item\label{C2} $2a_k+q_k-2>\delta_k$ for every $k$ with $\delta_k>0$.
\end{enumerate}
Suppose that there is $c\in(0,1]$ such that
\begin{enumerate}[label=\textup{(H\arabic*)},leftmargin=*]
\item\label{H1} $m_{c+n_b/2}(H_{b,d})$ and $\kappa^{(n_b)}_{H_{b,d}}(c)$ are finite for every $b$ and $d\in\cD_{g(b)}$, and $m_{c+1/2}(G_\nu)$ and $\kappa^{(1)}_{G_\nu}(c)$ are finite for every $\nu\in\cD_e$;
\item\label{H2} $R_b(c)\,\sigma_b(c)<1$ for every $b\in\cB$;
\item\label{H3} $R_G(c)<1$.
\end{enumerate}
Then the Gibbs chain $\Phi$ of Algorithm~\ref{alg:gibbs} is geometrically ergodic.
\end{theorem}

The conditions separate the two levels of the model. Conditions \ref{C1}, \ref{C2} and \ref{H2} involve the gamma shapes, the random-effects design and the random-effect laws, but not the error laws; for normal errors they have the form of the conditions of \citet{delacruz:humeniy:2026b}. When $Z$ has full column rank, \ref{C2} and \ref{H2} are void and \ref{C1} reads $2a_e+N-2>q$. The error laws enter only through \ref{A0}, the moment and growth conditions of \ref{H1}, and \ref{H3}, which does not involve the designs; no separate lower bound on the within-subject sample sizes is imposed. The reason, made precise in Section~\ref{sec:proofs}, is that the conditional variance of a residual is at most $(\lambda_e\omega_j)^{-1}$, and the precision $\lambda_e$ cancels against the tilt of $\omega_j$, so that a residual behaves like a random effect in a direction where the design carries no information, the situation that \ref{H2} controls for the random effects. For normal errors, $\kappa^{(1)}_{G}(c)=0$ for every $c$ and \ref{H3} holds trivially. No condition on the rank of $X$ is needed because $\beta$ has a proper normal prior. Under an improper uniform prior on $\beta$ the likelihood is constant along the null space of $X$, and $\rank(X)=p$ is needed for posterior propriety \citep{SunTsutakawaHe2001,rao:roy:2025}.

\begin{remark}[The exponent $c$]\label{rem:c}
For Student-$t$ errors with degrees of freedom on a grid with minimum $\nu_{\min}$, $R_G(c)=\Gamma(c+\frac12)\Gamma(\frac{\nu_{\min}+1}2-c)/\{\Gamma(\frac12)\Gamma(\frac{\nu_{\min}+1}2)\}$, and by Lemma~\ref{lem:families}(a) condition \ref{H3} holds, for $c\in(0,1]$, exactly when $c<\nu_{\min}/2$. With $c=1$, which corresponds to a drift function built from squared residuals, $R_G(1)=1/(\nu_{\min}-1)$ if $\nu_{\min}>1$ and $R_G(1)=\infty$ otherwise, so that \ref{H3} requires $\nu_{\min}>2$. A fractional exponent $c<\nu_{\min}/2$ makes \ref{H3} hold for every $\nu_{\min}>0$. This matters in practice: values $\nu\le2$ correspond to the strongest downweighting of outlying observations, and grids that include them let the data determine how heavy the tails are; in Section~\ref{sec:ortho} they carry posterior probability $0.27$.
\end{remark}

\subsection{Usual families and rescaling of the design}

The next lemma collects the quantities of Theorem~\ref{thm:main} for the usual families; it is proved in Section~\ref{sec:proof-cor}.

\begin{lemma}\label{lem:families}
Let $n\ge1$ and $c\in(0,1]$.
\begin{enumerate}[label=\textup{(\alph*)},leftmargin=*]
\item For $H_d=\Ga(d/2,d/2)$ and $H_\nu=\mathrm{Beta}(\nu,1)$, all moments $m_r$, $r>0$, are finite, $R^{(n)}_H(c)$ is given by \eqref{eq:Rt}, it decreases in the tail parameter, and $R^{(n)}_H(c)<1$ exactly when $c<A_H-\frac n2$, that is, $c<\frac d2$ for $H_d$ and $c<\nu$ for $H_\nu$.
\item The laws $\Ga(d/2,d/2)$, $d>0$, are mutually absolutely continuous, and so are the laws $\mathrm{Beta}(\nu,1)$, $\nu>0$.
\item For the contaminated normal law, whose mixing law puts mass $1-\pi_0$ at $1$ and $\pi_0$ at $w_0\in(0,1)$, and for normal-generalized inverse Gaussian laws with mixing law $\GIG(\varrho,\chi,\psi)$, $\chi>0$, and either $\psi>0$ or $\psi=0$ and $\varrho<-\frac n2$, one has $\kappa^{(n)}_H(c)=0$ for every $c$; so has the normal law, whose mixing law is the point mass at one. The case $\psi=0$ is the inverse gamma mixing law $\mathrm{IG}(\alpha,\beta_0)$, $\alpha=-\varrho$, of the variance-gamma family, for which $m_{c+n/2}<\infty$ exactly when $c<\alpha-\frac n2$.
\end{enumerate}
\end{lemma}

When all blocks have size one, the condition \ref{H2} can be weakened by rescaling the columns of $Z$. Call a set $J$ of $q-r_Z$ coordinates a \emph{pivot set} if the columns of $Z$ outside $J$ are linearly independent; the complement of any set of $r_Z$ linearly independent columns is one.

\begin{corollary}\label{cor:anydesign}
Suppose that all blocks have size one, and let $J$ be a pivot set. The conclusion of Theorem~\ref{thm:main} remains true if \ref{H2} is replaced by $R_j(c)<1$ for every $j\in J$.
\end{corollary}

The proof (Section~\ref{sec:proof-cor}) uses an equivariance property: the model with design $ZD_\gamma^{-1}$, random effects $D_\gamma u$ and weights $D_\gamma^{-2}\eta$, for a positive diagonal $D_\gamma$, is a reparametrization of the same model, its Gibbs chain is the image of $\Phi$ under a fixed bijection, and the errors, the residuals and therefore \ref{H3} are unchanged. Multiplying the coordinates in $J$ by a large constant concentrates the null space of the rescaled design on $J$. The argument extends that of \citet{delacruz:humeniy:2026} for normal errors.

\begin{corollary}\label{cor:families}
Assume \ref{C1}--\ref{C2}. Suppose that the errors are normal, Student-$t$ or slash with tail parameters on a finite grid, or contaminated normal, normal-generalized inverse Gaussian or variance-gamma with known parameters as in Lemma~\ref{lem:families}(c), with shape $\alpha>\frac12$ in the last case. Then the Gibbs chain is geometrically ergodic in each of the following cases.
\begin{enumerate}[label=\textup{(\alph*)},leftmargin=*]
\item All blocks have size one, the random effects of each component are of one of the types just listed (with shape $\alpha>\frac12$ for the variance-gamma law), and $Z$ is arbitrary.
\item The design is subject-specific, $Zu=\sum_bZ^{[b]}v_b$, with $v_b\in\R^{n_0}$ the random-effect vector of subject $b$ and $Z^{[b]}$ supported on the rows of subject $b$, and, for subjects in component $k$, $v_b\mid\lambda,\eta,d\sim\N_{n_0}(0,(\lambda_k\eta_b\Psi_k)^{-1})$ with a known positive definite matrix $\Psi_k$ and $\eta_b$ equal to one (normal random effects), $\Ga(d_k/2,d_k/2)$ or $\mathrm{Beta}(d_k,1)$, $d_k$ on a finite grid; that is, multivariate normal, Student-$t$ or slash random effects with scale matrices known up to unknown component-specific factors.
\item $Z$ has full column rank, the blocks are arbitrary, and each $H_{b,d}$ is the point mass at one or a Student-$t$ or slash mixing law with tail parameter on a finite grid; for instance, multivariate Student-$t$ random intercepts and slopes with a diagonal scale matrix whose entries are unknown.
\end{enumerate}
\end{corollary}

In case (b), after the transformation $v_b\mapsto\Psi_k^{1/2}v_b$, condition \ref{H2} reduces to $R_b(c)(\mathrm{nul}_b/n_0)^c<1$, where $\mathrm{nul}_b=n_0-\rank(Z^{[b]})$. Case (c) uses \ref{A1}: with a full-rank design every block lies in $\cB_0$. The scale matrices are known up to a factor in (b), or diagonal with unknown entries in (c); an unknown unstructured matrix with a Wishart prior is not covered (Section~\ref{sec:disc}).

\subsection{Linear regression with heavy-tailed errors}\label{sec:regression}

For $q=0$ the model reduces to the linear regression model $y_j\mid\beta,\lambda_e,\omega\sim\N(x_j^T\beta,(\lambda_e\omega_j)^{-1})$, $\omega_j\mid\nu\iid G_\nu$, with the independence prior $\beta\sim\N_p(\mu_\beta,\Sigma_\beta)$, $\lambda_e\sim\Ga(a_e,b_e)$, $\nu\sim\pi_e$, and the three-block sampler that draws $\lambda_e$, then $(\nu,\omega)$, then $\beta$.

\begin{remark}[The case $q=0$]\label{rem:q0}
The proof of Theorem~\ref{thm:main} applies to the regression model, the terms of the drift function that involve the random effects being absent: $r_Z=0$, condition \ref{C1} reads $2a_e+N-2>0$, which holds for $N\ge2$; Lemmas~\ref{lem:means}(a) and~\ref{lem:topology} hold with $W=X$ and no random-effect weights; and geometric ergodicity follows from the error parts of \ref{A0} and \ref{H1} together with \ref{H3}.
\end{remark}

A direct argument, however, gives a stronger conclusion under a weaker assumption, and for two scan orders.

\begin{proposition}\label{prop:uniform}
In the regression model, assume only that $m_{1/2}(G_\nu)<\infty$ for every $\nu\in\cD_e$. Then the three-block Gibbs sampler that draws $\lambda_e$, then $(\nu,\omega)$, then $\beta$ is uniformly ergodic, whatever $N$, $p$ and $X$, and so is the sampler that draws $(\nu,\omega)$, then $\lambda_e$, then $\beta$.
\end{proposition}

The proof, in Section~\ref{sec:proof-cor}, establishes a minorization of the two-step kernel over the whole state space. It rests on two features of the independence prior: the conditional covariance of $\beta$ is at most $\Sigma_\beta$, and the rate of the full conditional of $\lambda_e$ is at least $b_e$. The minorization constant decreases rapidly with $N$, so the result is qualitative. The argument does not extend to linear mixed models, because the conditional covariance of the random effects is not bounded uniformly in the state: their prior precision $\lambda_k\eta_i$ is not bounded away from zero. For that reason Theorem~\ref{thm:main} uses a drift function.

Proposition~\ref{prop:uniform} should be compared with the literature on regression with heavy-tailed errors. For a univariate response and the improper prior $\pi(\beta,\sigma^2)\propto\sigma^{-2}$, the results of \citet[Theorem~1]{hobe:jung:khar:qin:2018}, stated for multivariate regression, give geometric ergodicity when the mixing density is zero in a neighbourhood of the origin, or vanishes there faster than every polynomial, or behaves like a power of $\omega$ there with an exponent large enough relative to $N-p$; for Student-$t$ errors their sufficient condition reads $\nu>N-p+2$, so that it fails for fixed $\nu$ as the sample size grows. Under proper conjugate priors, in which $\beta$ given the scale is normal with covariance proportional to the scale and $(\beta,\lambda_e)$ are drawn jointly given the weights, \citet[Proposition~1]{back:hobe:2020} obtained geometric ergodicity when the mixing density is zero in a neighbourhood of the origin, or vanishes there faster than every polynomial, or behaves like $\omega^{c_0}$ there with $c_0$ large relative to the sample size, and \citet[Theorem~1]{hamu:2024} proved uniform ergodicity under the integrability condition $\int_0^\infty\omega^{1/2}h(\omega)\,d\omega<\infty$ on the mixing density $h$, which holds for Student-$t$ errors with any degrees of freedom. The independence prior used here was studied by \citet[Section~4]{back:hobe:jung:khar:2021}, who analysed a systematic-scan Gibbs sampler that updates the weights, then the scale, then $\beta$, and a hybrid-scan sampler. Their Theorem~2 gives a drift condition for each; for Student-$t$ errors the hybrid-scan sampler is geometrically ergodic for every $\nu$, while their sufficient condition for the systematic scan involves $\nu$, $N$ and the prior shape of the scale and may fail when that shape is small.

Proposition~\ref{prop:uniform} covers the scan order $\lambda_e$, $(\nu,\omega)$, $\beta$ and the systematic scan of \citet{back:hobe:jung:khar:2021}, allows the tail parameter to be unknown, and shows that under the independence prior neither a condition relating $\nu$ to $N$ and to the prior shape nor a condition on the behaviour of the mixing laws near the origin is needed: the mixing laws enter only through $m_{1/2}(G_\nu)<\infty$, the condition under which \citet{hamu:2024} obtained uniform ergodicity for the conjugate prior. The argument does not apply to the improper prior of \citet{hobe:jung:khar:qin:2018}, under which the conditional covariance of $\beta$ is not bounded; there, the conditions are on the rate at which the mixing density vanishes at the origin.

\subsection{Posterior moments}\label{sec:moments}

Geometric ergodicity yields a Markov chain central limit theorem for functions with a posterior moment of order larger than two, and strong consistency of batch-means estimators of the asymptotic covariance under slightly stronger moment conditions \citep{Jones2004,vats:fleg:jone:2019,bane:vats:2024}. The next result supplies these moments for the quantities usually monitored.

\begin{proposition}\label{prop:moments}
Suppose that $m_{1/2}(G_\nu)<\infty$ for every $\nu\in\cD_e$. Then, for all random-effect laws, $\beta$, $\log\lambda_e$ and $\log\lambda_k$, $k=1,\dots,K$, have finite posterior moments of all orders.
\end{proposition}

Under the assumptions of Theorem~\ref{thm:main}, the central limit theorem therefore holds for $g=(\beta^T,\log\sigma_e,\log\sigma_1,\dots,\log\sigma_K)^T$, with $\sigma_e=\lambda_e^{-1/2}$ and $\sigma_k=\lambda_k^{-1/2}$, and for the posterior probabilities of the tail parameters, which are expectations of bounded functions; and, since $g$ has posterior moments of all orders, the multivariate batch-means estimator of the asymptotic covariance of $g$ with batch size $\lfloor n^{t_b}\rfloor$ is strongly consistent for every $t_b\in(\frac12,1)$; we use $t_b=0.6$. Indeed, for a geometrically ergodic chain and a function with posterior moments of order larger than four, Theorem~2(b) of \citet{bane:vats:2024} gives a strong invariance principle with rate $n^{1/4}\log n$, and Lemma~\ref{lem:bm} in Section~\ref{sec:proof-cor} deduces the strong consistency from it for the integer batch sizes $\lfloor n^{t_b}\rfloor$; see \citet{vats:fleg:jone:2019} for general conditions on the batch sizes. These are the Monte Carlo standard errors used in Sections~\ref{sec:sim} and~\ref{sec:app}.

\section{Proofs}\label{sec:proofs}

Norms of vectors are Euclidean and $\norm{A}_2$ is the spectral norm of a matrix; $A^+$ is the Moore--Penrose inverse, and $A\pe B$ means that $B-A$ is non-negative definite. Constants denoted $C$, possibly with subscripts, are finite, may change from line to line, and do not depend on the state of the chain.

\subsection{Auxiliary results}

Lemma~\ref{lem:trace} separates the row space of a design from its null space.

\begin{lemma}\label{lem:trace}
Let $A$ be an $m\times n$ matrix, $\upsilon>0$, $\Upsilon=\diag(\upsilon_1,\dots,\upsilon_n)$ with $\upsilon_i>0$, and $S=\upsilon A^TA+\Upsilon$. Let $\Pi_A$ be the orthogonal projection onto $\mathcal N(A)$, $P_A=I-\Pi_A$ and $\tilde\ell_i=(\Pi_A)_{ii}$. For every symmetric $Q\succeq S$:
\begin{enumerate}[label=\textup{(\alph*)},leftmargin=*]
\item $\Pi_AQ^{-1}\Pi_A\pe\Pi_A\Upsilon^{-1}\Pi_A$ and $P_AQ^{-1}P_A\pe\upsilon^{-1}(A^TA)^+$;
\item $\tr(Q^{-1})\le\upsilon^{-1}\tr\{(A^TA)^+\}+\sum_i\tilde\ell_i\upsilon_i^{-1}$;
\item $\tr(AQ^{-1}A^T)\le\upsilon^{-1}\rank(A)$.
\end{enumerate}
\end{lemma}

\begin{proof}
(a) Since $Q\succeq S\succeq\Upsilon$, $Q^{-1}\pe\Upsilon^{-1}$, which gives the first bound. For the second, let $x\in\R^n$ and $v=P_Ax$, which lies in the row space of $A$, that is, in the range of $M=A^TA$. For a positive definite $Q$, $v^TQ^{-1}v=\sup_z\{2z^Tv-z^TQz\}$, and $Q\succeq\upsilon M$ gives $v^TQ^{-1}v\le\sup_z\{2z^Tv-\upsilon z^TMz\}=\upsilon^{-1}v^TM^+v$, the supremum being attained at $z=\upsilon^{-1}M^+v$ because $v$ is in the range of $M$. Since $M^+=P_AM^+P_A$, $v^TM^+v=x^TM^+x$. (b) Since $P_A$ and $\Pi_A$ are idempotent, sum to $I$ and satisfy $\Pi_AP_A=0$, $\tr(Q^{-1})=\tr(Q^{-1}P_A)+\tr(Q^{-1}\Pi_A)=\tr(P_AQ^{-1}P_A)+\tr(\Pi_AQ^{-1}\Pi_A)$, and (a) gives the bound, with $\tr(\Pi_A\Upsilon^{-1}\Pi_A)=\sum_i\upsilon_i^{-1}(\Pi_A)_{ii}$. (c) Since $A\Pi_A=0$, $AQ^{-1}A^T=AP_AQ^{-1}P_AA^T\pe\upsilon^{-1}A(A^TA)^+A^T$, which is $\upsilon^{-1}$ times the orthogonal projection onto the range of $A$.
\end{proof}

Lemma~\ref{lem:tilted} concerns the tilted laws \eqref{eq:tilted}.

\begin{lemma}\label{lem:tilted}
Let $H$ be a probability on $\R_+$, $n\ge1$ with $m_{n/2}(H)<\infty$, and $c\in(0,1]$.
\begin{enumerate}[label=\textup{(\alph*)},leftmargin=*]
\item $\sup_{s\ge0}\E^{(n)}_s[\eta^c]=m_{c+n/2}(H)/m_{n/2}(H)$.
\item If $\kappa^{(n)}_H(c)<\infty$, then for every $\kappa'>\kappa^{(n)}_H(c)$ there is $C<\infty$ with $\E^{(n)}_s[\eta^{-c}]\le\kappa's^c+C$ for all $s\ge0$.
\end{enumerate}
\end{lemma}

\begin{proof}
For $0\le s<t$, $H^{(n)}_t$ has density proportional to $e^{-(t-s)\eta}$ with respect to $H^{(n)}_s$, which is non-increasing in $\eta$, so $H^{(n)}_t$ is stochastically smaller than $H^{(n)}_s$. Hence $s\mapsto\E^{(n)}_s[\eta^c]$ is non-increasing, and its supremum is its value at $s=0$, which proves (a); and $s\mapsto\E^{(n)}_s[\eta^{-c}]$ is non-decreasing. By the definition of the upper limit there is $s_0$ with $\E^{(n)}_s[\eta^{-c}]\le\kappa's^c$ for $s\ge s_0$, and for $s<s_0$ monotonicity gives $\E^{(n)}_s[\eta^{-c}]\le\E^{(n)}_{s_0}[\eta^{-c}]\le\kappa's_0^c$, which is finite.
\end{proof}

The third lemma bounds the conditional mean of $\theta$ uniformly in the weights. It rests on a bound of \citet{Stewart1989} and \citet{OLeary1990}: if $A$ has full column rank, then
\begin{equation}\label{eq:stewart}
\xi(A):=\sup_D\norm{A(A^TDA)^{-1}A^TD}_2<\infty,
\end{equation}
the supremum being over positive definite diagonal matrices $D$. Since $(A^TDA)^{-1}A^TD$ equals $A^+A(A^TDA)^{-1}A^TD$, also $\sup_D\norm{(A^TDA)^{-1}A^TD}_2\le\norm{A^+}_2\,\xi(A)$.

\begin{lemma}\label{lem:means}
\begin{enumerate}[label=\textup{(\alph*)},leftmargin=*]
\item There are finite constants $K_1,K_2$, depending only on $X$, $Z$, $y$, $\mu_\beta$ and $\Sigma_\beta$, such that $\norm{\E(\theta\mid\lambda,\omega,\eta)}\le K_1$ and $\norm{y-W\E(\theta\mid\lambda,\omega,\eta)}\le K_2$ for all $\lambda\in\R_+^{K+1}$, $\omega\in\R_+^N$ and $\eta\in\R_+^{|\cB|}$.
\item $\xi_Z:=\sup_\Omega\norm{(Z^T\Omega Z)^+Z^T\Omega}_2<\infty$, the supremum being over positive definite diagonal $\Omega$ ($\xi_Z=0$ if $r_Z=0$), and $(Z^T\Omega Z)^+=B_\Omega\Omega^{-1}B_\Omega^T$ with $B_\Omega=(Z^T\Omega Z)^+Z^T\Omega$.
\end{enumerate}
\end{lemma}

\begin{proof}
(a) The conditional mean minimizes $\lambda_e\norm{\Omega^{1/2}(y-W\theta)}^2+\norm{\Sigma_\beta^{-1/2}(\beta-\mu_\beta)}^2+\norm{\Lambda_{\lambda,\eta}^{1/2}u}^2$. Let $\tilde A$ be the matrix with row blocks $W$, $(\Sigma_\beta^{-1/2}\ 0)$ and $(0\ I_q)$, which has full column rank, $\tilde y=(y^T,(\Sigma_\beta^{-1/2}\mu_\beta)^T,0^T)^T$ and $D=\diag(\lambda_e\Omega,I_p,\Lambda_{\lambda,\eta})$. Then $\E(\theta\mid\lambda,\omega,\eta)=(\tilde A^TD\tilde A)^{-1}\tilde A^TD\tilde y$, whose norm is at most $\norm{\tilde A^+}_2\xi(\tilde A)\norm{\tilde y}$, and $y-W\E(\theta\mid\lambda,\omega,\eta)$ is a sub-vector of $\{I-\tilde A(\tilde A^TD\tilde A)^{-1}\tilde A^TD\}\tilde y$, whose norm is at most $\{1+\xi(\tilde A)\}\norm{\tilde y}$.
(b) If $r_Z=0$ there is nothing to prove. Otherwise write $Z=Z_1F$ with $Z_1$ ($N\times r_Z$) of full column rank and $F$ ($r_Z\times q$) of full row rank, and $G_\Omega=Z_1^T\Omega Z_1$. Then $(F^TG_\Omega F)^+=F^+G_\Omega^{-1}(F^+)^T$. Indeed, let $H=F^TG_\Omega F$, $J=F^+G_\Omega^{-1}(F^+)^T$ and $\Pi_F=F^+F$, which is symmetric. Since $FF^+=I_{r_Z}$ and $(F^+)^TF^T=(FF^+)^T=I_{r_Z}$, we have $HJ=F^TG_\Omega G_\Omega^{-1}(F^+)^T=(F^+F)^T=\Pi_F$ and $JH=F^+G_\Omega^{-1}G_\Omega F=\Pi_F$, so that $HJ$ and $JH$ are symmetric, $HJH=\Pi_F^TH=F^T(F^+)^TF^TG_\Omega F=H$ and $JHJ=\Pi_FJ=F^+FF^+G_\Omega^{-1}(F^+)^T=J$. These are the four Moore--Penrose conditions, so $J=H^+$. Hence $B_\Omega=F^+G_\Omega^{-1}Z_1^T\Omega=F^+Z_1^+\{Z_1G_\Omega^{-1}Z_1^T\Omega\}$, and \eqref{eq:stewart} gives $\xi_Z\le\norm{F^+}_2\norm{Z_1^+}_2\xi(Z_1)$. Finally $B_\Omega\Omega^{-1}B_\Omega^T=S^+SS^+=S^+$ with $S=Z^T\Omega Z$. If $r_Z=0$, then $Z=0$ and $B_\Omega=0$.
\end{proof}

The next lemma attributes the rank deficiency of $Z$ to its components; it is Lemma~5 of \citet{delacruz:humeniy:2026b}, and we include its short proof.

\begin{lemma}\label{lem:blocklev}
Let $\Lambda$ be a positive diagonal $q\times q$ matrix, $\mathcal S=\Lambda\,\mathcal N(Z)$ and $\Pi_{\mathcal S}$ the orthogonal projection onto $\mathcal S$. For every $k$, $\sum_{i:k(i)=k}(\Pi_{\mathcal S})_{ii}\le\delta_k$, and $\delta_k$ is the dimension of the projection of $\mathcal N(Z)$ on the coordinates of component $k$.
\end{lemma}

\begin{proof}
Let $P_k$ be the coordinate projection on component $k$. Then $\sum_{i:k(i)=k}(\Pi_{\mathcal S})_{ii}=\tr(P_k\Pi_{\mathcal S}P_k)$, the trace of a non-negative definite matrix with eigenvalues in $[0,1]$, which is at most its rank, $\dim P_k\mathcal S$. Since $\Lambda$ is diagonal and invertible, $\dim P_k\mathcal S=\dim\Lambda P_k\mathcal N(Z)=\dim P_k\mathcal N(Z)$. The kernel of $v\mapsto P_kv$ on $\mathcal N(Z)$ consists of the $v\in\mathcal N(Z)$ that vanish on component $k$, a space isomorphic to $\mathcal N(Z_{-k})$, where $Z_{-k}$ is $Z$ without block $Z_k$. Hence $\dim P_k\mathcal N(Z)=(q-r_Z)-(q-q_k-r_{-k})=\delta_k$.
\end{proof}

We also use elementary facts. For $p>0$ and $\epsilon>0$ there is $C_{\epsilon,p}$ with $(x+y)^p\le(1+\epsilon)x^p+C_{\epsilon,p}y^p$ for $x,y\ge0$: if $y\le\delta x$ with $(1+\delta)^p=1+\epsilon$ the bound holds with any $C_{\epsilon,p}$, and otherwise $(x+y)^p\le(1+\delta^{-1})^py^p$. If $Y\sim\N(m,\varsigma^2)$ and $c\in(0,1]$, then $|Y|\le\varsigma|\xi|+|m|$ with $\xi$ standard normal, and
\begin{equation}\label{eq:normalmoment}
\E|Y|^{2c}\le(1+\epsilon)\mu_c\varsigma^{2c}+C_{\epsilon,2c}|m|^{2c},\qquad\mu_c=\E|\xi|^{2c}=\frac{2^c\Gamma(c+\frac12)}{\Gamma(\frac12)} .
\end{equation}
Moreover $(\sum_jx_j)^c\le\sum_jx_j^c$ for $x_j\ge0$, and $\E[V^c]\le(\E V)^c$ for $V\ge0$ by Jensen's inequality.

\begin{lemma}\label{lem:chisq}
If $\xi\sim\N_n(0,\Sigma)$ and $c\in(0,1]$, then $\E\norm\xi^{2c}\le\vartheta_n(c)(\tr\Sigma)^c$, with equality when $\Sigma$ is a multiple of $I_n$.
\end{lemma}

\begin{proof}
If $\varpi_1,\dots,\varpi_n\ge0$ are the eigenvalues of $\Sigma$, $\norm\xi^2$ has the law of $\sum_i\varpi_i\zeta_i^2$ with independent standard normal $\zeta_i$. The function $\phi(\varpi)=\E(\sum_i\varpi_i\zeta_i^2)^c$ is concave and symmetric on $[0,\infty)^n$; averaging over permutations, $\phi(\varpi)\le\phi(\bar\varpi1_n)$ with $\bar\varpi=\tr\Sigma/n$, and $\phi(\bar\varpi1_n)=\bar\varpi^c2^c\Gamma(c+\frac n2)/\Gamma(\frac n2)=\vartheta_n(c)(\tr\Sigma)^c$.
\end{proof}

The last lemma gives the topological properties needed to apply drift criteria; its proof is in Appendix~\ref{app:topology}.

\begin{lemma}\label{lem:topology}
Under \ref{A0}, the marginal chain and $\Phi$ are Harris ergodic, and every compact subset of $\mathsf X$ is petite for the marginal chain. If the marginal chain is geometrically ergodic, so is $\Phi$.
\end{lemma}

Theorem~\ref{thm:main} follows once we find $v:\mathsf X\to[1,\infty)$ with compact sublevel sets such that, for some $\rho<1$ and $L<\infty$,
\begin{equation}\label{eq:drift}
\E'v\le\rho\,v(\omega',\eta',\theta')+L\qquad\text{for all }(\omega',\eta',\theta')\in\mathsf X,
\end{equation}
where primes denote the current state and $\E'$ the expectation after one sweep of the marginal chain from it. Indeed, given \eqref{eq:drift}, choose $\tilde\rho\in(\rho,1)$ and $R>L/(\tilde\rho-\rho)$, and let $C_R=\{v\le R\}$, which is compact and hence petite by Lemma~\ref{lem:topology}. Outside $C_R$, $L<(\tilde\rho-\rho)v$, so that $\E'v\le\tilde\rho v$; on $C_R$, $\E'v\le\tilde\rho v+L$. Hence, with $P_m$ the kernel of the marginal chain, $P_mv\le\tilde\rho v+L\mathbf 1_{C_R}$, which is the drift condition (V4) of \citet{meyn:twee:1993} with a petite set, and their Theorem~15.0.1 gives geometric ergodicity of the marginal chain, hence of $\Phi$ by Lemma~\ref{lem:topology}. We write $r_j'=y_j-w_j^T\theta'$ and $V'$ for the value of a function $V$ at the current state.

\subsection{Conditional moments of the regression parameters}\label{sec:condmoments}

Fix $(\lambda,\omega,\eta)$. Let $T=\lambda_eX^T\Omega X+\Sigma_\beta^{-1}$, $\bar M=I-\lambda_e\Omega^{1/2}XT^{-1}X^T\Omega^{1/2}$ and $Q=\lambda_eZ^T\Omega^{1/2}\bar M\Omega^{1/2}Z+\Lambda_{\lambda,\eta}$. The Schur complement of $T$ in $P$ is $Q$, so $\Var(u\mid\lambda,\omega,\eta)=Q^{-1}$. By the Woodbury identity $\bar M=(I+\lambda_e\Omega^{1/2}X\Sigma_\beta X^T\Omega^{1/2})^{-1}$, so $0\pe\bar M\pe I$ and, with $\varsigma_{\max}$ the largest singular value of $X\Sigma_\beta^{1/2}$ and $\bar\omega=\max_j\omega_j$, $\bar M\succeq(1+\lambda_e\bar\omega\varsigma_{\max}^2)^{-1}I$. Hence
\begin{equation}\label{eq:Qlb}
Q\succeq \tau_{\lambda,\omega}Z^T\Omega Z+\Lambda_{\lambda,\eta},\qquad \tau_{\lambda,\omega}^{-1}=\lambda_e^{-1}+\bar\omega\varsigma_{\max}^2,\qquad \tau_{\lambda,\omega}^{-c}\le\lambda_e^{-c}+\varsigma_{\max}^{2c}\bar\omega^c .
\end{equation}
Write $\Pi=\Pi_Z$, $P_Z=I-\Pi$ and $B_\Omega$ as in Lemma~\ref{lem:means}(b), whose entries are bounded by $\xi_Z$ in absolute value.

\begin{enumerate}[label=(M\arabic*),leftmargin=*]
\item\label{M1} \emph{Residuals.} Let $D_0=\diag(\Sigma_\beta^{-1},\Lambda_{\lambda,\eta})$. Since $P\succeq\lambda_e\omega_jw_jw_j^T+D_0$, the Sherman--Morrison formula gives $\Var(r_j\mid\lambda,\omega,\eta)=w_j^TP^{-1}w_j\le t_j/(1+\lambda_e\omega_jt_j)\le(\lambda_e\omega_j)^{-1}$, with $t_j=w_j^TD_0^{-1}w_j$; and $|\E(r_j\mid\lambda,\omega,\eta)|\le K_2$ by Lemma~\ref{lem:means}(a).
\item\label{M2} \emph{Weighted residuals.} Given $(\lambda,\omega,\eta,u)$, $\beta$ is normal with precision $T$, and $\Omega^{1/2}\E(X\beta+Zu\mid\lambda,\omega,\eta,u)$ is a constant plus $\bar M\Omega^{1/2}Zu$. By the law of total variance, $\Var(\Omega^{1/2}W\theta\mid\lambda,\omega,\eta)=\Omega^{1/2}XT^{-1}X^T\Omega^{1/2}+\bar M\Omega^{1/2}ZQ^{-1}Z^T\Omega^{1/2}\bar M$. The first term has trace at most $\bar\omega\tr(X\Sigma_\beta X^T)$, since $T^{-1}\pe\Sigma_\beta$. With $A=\bar M^{1/2}\Omega^{1/2}Z$ we have $Q=\lambda_eA^TA+\Lambda_{\lambda,\eta}$, and, since $\bar M\pe I$, the trace of the second term is at most $\tr(AQ^{-1}A^T)\le\lambda_e^{-1}\rank A\le\lambda_e^{-1}r_Z$ by Lemma~\ref{lem:trace}(c). With Lemma~\ref{lem:means}(a),
\[
\E\big(\norm{\Omega^{1/2}r}^2\mid\lambda,\omega,\eta\big)\le\bar\omega\{K_2^2+\tr(X\Sigma_\beta X^T)\}+r_Z\lambda_e^{-1}.
\]
\item\label{M3} \emph{Random effects.} Apply Lemma~\ref{lem:trace}(a) with $A=\Omega^{1/2}Z$, whose null space is $\mathcal N(Z)$, $\upsilon=\tau_{\lambda,\omega}$ and $\Upsilon=\Lambda_{\lambda,\eta}$, using \eqref{eq:Qlb}: $\Pi Q^{-1}\Pi\pe\Pi\Lambda_{\lambda,\eta}^{-1}\Pi$ and $P_ZQ^{-1}P_Z\pe \tau_{\lambda,\omega}^{-1}(Z^T\Omega Z)^+=\tau_{\lambda,\omega}^{-1}B_\Omega\Omega^{-1}B_\Omega^T$. Since $(Q^{-1})_{ii}^{1/2}\le\norm{Q^{-1/2}\Pi e_i}+\norm{Q^{-1/2}P_Ze_i}$,
\[
(Q^{-1})_{ii}\le(1+\epsilon)\sum_{j}\Pi_{ij}^2(\lambda_{k(j)}\eta_{b(j)})^{-1}+C_{\epsilon,2}\,\xi_Z^2\,\tau_{\lambda,\omega}^{-1}\sum_{l=1}^N\omega_l^{-1}.
\]
\item\label{M4} \emph{Weighted random effects.} The matrix $\Deta=\diag(\eta_{b(1)},\dots,\eta_{b(q)})$ satisfies, with $\Lambda_\lambda=\diag(\lambda_{k(i)})$, by \eqref{eq:Qlb} and congruence with $\Deta^{-1/2}$, since $\Lambda_{\lambda,\eta}=\Lambda_\lambda\Deta$,
\[
\Deta^{1/2}Q^{-1}\Deta^{1/2}\pe(\tau_{\lambda,\omega}\Deta^{-1/2}Z^T\Omega Z\Deta^{-1/2}+\Lambda_\lambda)^{-1}.
\] Apply Lemma~\ref{lem:trace}(b) with $A=\Omega^{1/2}Z\Deta^{-1/2}$, whose null space is $\Deta^{1/2}\mathcal N(Z)$: by Lemma~\ref{lem:blocklev}, the diagonal entries $\tilde\ell_i$ of $\Pi_A$ satisfy $\sum_{i:k(i)=k}\tilde\ell_i\le\delta_k$. Moreover $\tr\{(A^TA)^+\}=\tr\{(AA^T)^+\}$, and $AA^T=\Omega^{1/2}Z\Deta^{-1}Z^T\Omega^{1/2}\succeq(\max_b\eta_b)^{-1}\Omega^{1/2}ZZ^T\Omega^{1/2}$, two matrices with the same range; since $M_1\succeq M_2$ implies $M_2^+\succeq M_1^+$ for non-negative definite matrices with a common range, $\tr\{(AA^T)^+\}\le\max_b\eta_b\tr\{(\Omega^{1/2}ZZ^T\Omega^{1/2})^+\}$, and the last trace equals $\tr\{(Z^T\Omega Z)^+\}$ because $\Omega^{1/2}ZZ^T\Omega^{1/2}$ and $Z^T\Omega Z$ have the same non-zero eigenvalues. Finally $\tr\{(Z^T\Omega Z)^+\}=\sum_l\omega_l^{-1}\norm{B_\Omega e_l}^2\le\xi_Z^2\sum_l\omega_l^{-1}$. Hence
\[
\tr(\Deta^{1/2}Q^{-1}\Deta^{1/2})\le\xi_Z^2\,\tau_{\lambda,\omega}^{-1}\max_b\eta_b\sum_l\omega_l^{-1}+\sum_{k}\delta_k\lambda_k^{-1}.
\]
\item\label{M5} \emph{Fixed effects.} Given $(\lambda,\omega,\eta)$, $\beta$ is normal with mean of norm at most $K_1$ and covariance matrix at most $\Sigma_\beta$, because $P\succeq\diag(\Sigma_\beta^{-1},\Lambda_{\lambda,\eta})$.
\end{enumerate}

\subsection{Moments of the weights and the scales}

Fix $c$ as in \ref{H1}--\ref{H3}, and fix $\epsilon>0$ so small that the quantities $\gamma_e$ and $\bar\gamma$ defined in Section~\ref{sec:proof-main} are smaller than one. This is possible by \ref{H2} and \ref{H3}, because $\gamma_e$ and $\bar\gamma$ depend only on $\epsilon$ and on the $\kappa$'s, and tend to $R_G(c)$ and $\max_{b\notin\cB_0}R_b(c)\sigma_b(c)$ as $\epsilon\to0$. All constants below depend on this $\epsilon$, but not on the coefficients $\alpha_1,\dots,\alpha_4$ of the drift function, which are chosen last. By \ref{A0}, \ref{H1} and Lemma~\ref{lem:tilted}, applied to each $H_{b,d}$ and each $G_\nu$, there are $M_c$ and $C_0$ such that, with $\kappa_b'=\max_d\kappa^{(n_b)}_{H_{b,d}}(c)+\epsilon$, $\kappa_e'=\max_\nu\kappa^{(1)}_{G_\nu}(c)+\epsilon$, every tilted law of a block weight satisfies $\E[\eta^c]\le M_c$ and $\E[\eta^{-c}]\le\kappa_b's^c+C_0$, and every tilted law of an error weight satisfies $\E[\omega^c]\le M_c$ and $\E[\omega^{-c}]\le\kappa_e's^c+C_0$, for all tilting parameters $s\ge0$. Given $(\lambda,\theta')$, the law of $\omega_j$ is a mixture over $\nu$ of tilted laws with parameter $\lambda_er_j'^2/2$, and that of $\eta_b$ a mixture over $d_{g(b)}$ of tilted laws with parameter $s_b'=\frac12\sum_{i\in b}\lambda_{k(i)}u_i'^2$. Hence
\begin{equation}\label{eq:weights}
\E[\omega_j^c\mid\lambda,\theta']\le M_c,\qquad\lambda_e^{-c}\E[\omega_j^{-c}\mid\lambda,\theta']\le\kappa_e'2^{-c}|r_j'|^{2c}+C_0\lambda_e^{-c},
\end{equation}
\begin{equation}\label{eq:etamoments}
\E[\eta_b^c\mid\lambda,\theta']\le M_c,\qquad\E[\eta_b^{-c}\mid\lambda,\theta']\le\kappa_b'2^{-c}\Big(\max_k\lambda_k\Big)^c\norm{u_b'}^{2c}+C_0,
\end{equation}
and, for $b\notin\cB_0$, which lies in the single component $k(b)$ by \ref{A1},
\begin{equation}\label{eq:etamoments2}
\lambda_{k(b)}^{-c}\E[\eta_b^{-c}\mid\lambda,\theta']\le\kappa_b'2^{-c}\norm{u_b'}^{2c}+C_0\lambda_{k(b)}^{-c}.
\end{equation}
Given $(\lambda,\theta')$, the block $(\nu,\omega)$ is independent of $(d,\eta)$, and, given also $\nu$, the $\omega_j$ are independent. Since $M_c$ does not depend on $\nu$, products are bounded factor by factor; for instance, using $\bar\omega^c\le\sum_l\omega_l^c$,
\begin{equation}\label{eq:products}
\E[\bar\omega^c\omega_j^{-c}\mid\lambda,\theta']\le1+(N-1)M_c\E[\omega_j^{-c}\mid\lambda,\theta'],\qquad\E[\eta_b^c\,\omega_j^{-c}\mid\lambda,\theta']\le M_c\E[\omega_j^{-c}\mid\lambda,\theta'].
\end{equation}
From the gamma full conditionals and Jensen's inequality,
\begin{equation}\label{eq:lambdamoments}
\E'[\lambda_e^{-c}]\le\Big(\frac{2b_e+\norm{\Omega'^{1/2}r'}^2}{2a_e+N-2}\Big)^c,\quad\E'[\lambda_e^c]\le\zeta_e^c,\quad\E'[\lambda_k^{-c}]\le\Big(\frac{2b_k+\norm{D_{\eta',k}^{1/2}u_k'}^2}{2a_k+q_k-2}\Big)^c,\quad\E'[\lambda_k^c]\le\zeta_k^c,
\end{equation}
where $\zeta_e=(2a_e+N)/(2b_e)$, $\zeta_k=(2a_k+q_k)/(2b_k)$, and $u_k$ and $D_{\eta,k}$ are the sub-vector and sub-matrix of $u$ and $\Deta$ for component $k$. The first bound is valid because $2a_e+N-2>r_Z\ge0$ by \ref{C1}; the third is used only for $k$ with $\delta_k>0$, and is then valid by \ref{C2}.

\subsection{Proof of Theorem~\ref{thm:main}}\label{sec:proof-main}

Let
\[
v=\alpha_1V_1+\alpha_2V_2+\alpha_3V_3+\alpha_4V_4+V_5+V_6,
\]
\[
V_1=\sum_{b\in\cB}\norm{u_b}^{2c},\quad V_2=\norm{\Deta^{1/2}u}^{2c},\quad V_3=\sum_{j=1}^N|r_j|^{2c},\quad V_4=\norm{\Omega^{1/2}r}^{2c},
\]
\[
V_5=\sum_{b\in\cB}(\eta_b^c+\eta_b^{-c})+\sum_{j=1}^N(\omega_j^c+\omega_j^{-c}),\qquad V_6=\norm\beta^{2c},
\]
with constants $\alpha_1,\alpha_3,\alpha_4>0$ and $\alpha_2\ge0$ to be chosen, where $\alpha_2=0$ if no $\delta_k$ is positive and $\alpha_2>0$ otherwise. Then $v\ge2(|\cB|+N)\ge1$.

\emph{Sublevel sets are compact.} If $v\le\bar v$, each $\eta_b$ and each $\omega_j$ lies in $[\bar v^{-1/c},\bar v^{1/c}]$, $\norm{u_b}^{2c}\le\bar v/\alpha_1$ for every $b$ and $\norm\beta^{2c}\le\bar v$. The set $\{v\le\bar v\}$ is closed in $\mathsf X$, since $v$ is continuous, and it is contained in the product of the sets $[\bar v^{-1/c},\bar v^{1/c}]\cap\mathsf S_b$, $[\bar v^{-1/c},\bar v^{1/c}]\cap\mathsf S_e$ and a closed ball of $\R^{p+q}$, which is compact because the supports are closed in $\R_+$. No condition on the rank of $X$ is needed, because $V_6$ controls $\beta$ directly.

\emph{The term $V_4$.} By \ref{M2}, Jensen's inequality and $(x+y)^c\le x^c+y^c$, $\E(V_4\mid\lambda,\omega,\eta)\le C\bar\omega^c+r_Z^c\lambda_e^{-c}$. By \eqref{eq:weights}, $\E[\bar\omega^c\mid\lambda,\theta']\le NM_c$, and by \eqref{eq:lambdamoments}
\[
\E'V_4\le A_{44}V_4'+L_4,\qquad A_{44}=\Big(\frac{r_Z}{2a_e+N-2}\Big)^c<1
\]
by \ref{C1}.

\emph{The term $V_3$.} By \ref{M1} and \eqref{eq:normalmoment}, $\E(|r_j|^{2c}\mid\lambda,\omega,\eta)\le(1+\epsilon)\mu_c\lambda_e^{-c}\omega_j^{-c}+C_{\epsilon,2c}K_2^{2c}$. By \eqref{eq:weights}, the scale $\lambda_e$ cancels:
\[
\E(|r_j|^{2c}\mid\lambda,\theta')\le(1+\epsilon)\mu_c\kappa_e'2^{-c}|r_j'|^{2c}+C\lambda_e^{-c}+C.
\]
Since $\mu_c2^{-c}=\Gamma(c+\frac12)/\Gamma(\frac12)$, the coefficient of $|r_j'|^{2c}$ is $\gamma_e:=(1+\epsilon)\Gamma(c+\frac12)\Gamma(\frac12)^{-1}\kappa_e'$, which is smaller than one by the choice of $\epsilon$. With \eqref{eq:lambdamoments}, $\E'V_3\le\gamma_eV_3'+A_{34}V_4'+L_3$.

\emph{The term $V_1$.} Given $(\lambda,\omega,\eta)$, write $u_b=m_b+\xi_b$ with $\norm{m_b}\le K_1$ by Lemma~\ref{lem:means}(a) and $\xi_b\sim\N_{n_b}(0,\Sigma_b)$. By the elementary inequality and Lemma~\ref{lem:chisq}, $\E\norm{u_b}^{2c}\le(1+\epsilon)\vartheta_{n_b}(c)(\tr\Sigma_b)^c+C_{\epsilon,2c}K_1^{2c}$. Summing \ref{M3} over $i\in b$ and grouping the indices $j$ by blocks, and noting that $\Pi_{ij}\ne0$ only if $b(j)\notin\cB_0$, in which case $\lambda_{k(j)}=\lambda_{k(b(j))}$ by \ref{A1},
\[
\tr\Sigma_b\le(1+\epsilon)\sum_{b'\notin\cB_0}F_{bb'}(\lambda_{k(b')}\eta_{b'})^{-1}+C\,\tau_{\lambda,\omega}^{-1}\sum_l\omega_l^{-1}.
\]
Using $(\sum_jx_j)^c\le\sum_jx_j^c$ and $(1+\epsilon)^c\le1+\epsilon$,
\[
\E(V_1\mid\lambda,\omega,\eta)\le(1+\epsilon)^2\sum_{b'\notin\cB_0}\Big(\sum_b\vartheta_{n_b}(c)F_{bb'}^c\Big)\lambda_{k(b')}^{-c}\eta_{b'}^{-c}+C\,\tau_{\lambda,\omega}^{-c}\sum_l\omega_l^{-c}+C .
\]
For the first term, \eqref{eq:etamoments2} shows that the coefficient of $\norm{u_{b'}'}^{2c}$ in its conditional expectation given $(\lambda,\theta')$ is $(1+\epsilon)^2\kappa_{b'}'2^{-c}\sum_b\vartheta_{n_b}(c)F_{bb'}^c$. Since $2^{-c}\vartheta_{n_{b'}}(c)n_{b'}^c=\Gamma(c+\frac{n_{b'}}2)/\Gamma(\frac{n_{b'}}2)$, this coefficient equals $(1+\epsilon)^2\kappa'_{b'}\Gamma(c+\frac{n_{b'}}2)\Gamma(\frac{n_{b'}}2)^{-1}\sigma_{b'}(c)$, which is at most
\[
\bar\gamma:=(1+\epsilon)^2\max_{b'\notin\cB_0}\kappa'_{b'}\frac{\Gamma(c+\frac{n_{b'}}2)}{\Gamma(\frac{n_{b'}}2)}\sigma_{b'}(c)<1
\]
by the choice of $\epsilon$ ($\bar\gamma=0$ if $\cB_0=\cB$). The remainder of the first term is at most $C\sum_{k:\delta_k>0}\lambda_k^{-c}$, because a block $b'\notin\cB_0$ lies in a component with $\delta_{k(b')}>0$ by Lemma~\ref{lem:blocklev}; by \eqref{eq:lambdamoments} and $\norm{D_{\eta',k}^{1/2}u_k'}\le\norm{D_{\eta'}^{1/2}u'}$, its $\E'$-expectation is at most $A_{12}V_2'+C$. For the second term, \eqref{eq:Qlb} gives $\tau_{\lambda,\omega}^{-c}\omega_l^{-c}\le\lambda_e^{-c}\omega_l^{-c}+\varsigma_{\max}^{2c}\bar\omega^c\omega_l^{-c}$. By \eqref{eq:weights}, $\E[\lambda_e^{-c}\omega_l^{-c}\mid\lambda,\theta']\le\kappa_e'2^{-c}|r_l'|^{2c}+C_0\lambda_e^{-c}$, and by \eqref{eq:products} and \eqref{eq:weights}, $\E[\bar\omega^c\omega_l^{-c}\mid\lambda,\theta']\le1+(N-1)M_c\{\kappa_e'2^{-c}\lambda_e^c|r_l'|^{2c}+C_0\}$. With \eqref{eq:lambdamoments},
\[
\E'V_1\le\bar\gamma V_1'+A_{12}V_2'+A_{13}V_3'+A_{14}V_4'+L_1,
\]
with $A_{12}=0$ if no $\delta_k$ is positive.

\emph{The term $V_2$ (only if some $\delta_k>0$).} By \ref{M4} and Lemma~\ref{lem:means}(a), $\E(\norm{\Deta^{1/2}u}^2\mid\lambda,\omega,\eta)\le K_1^2\sum_i\eta_{b(i)}+\xi_Z^2\tau_{\lambda,\omega}^{-1}\max_b\eta_b\sum_l\omega_l^{-1}+\sum_{k:\delta_k>0}\delta_k\lambda_k^{-1}$, so that
\[
\E(V_2\mid\lambda,\omega,\eta)\le K_1^{2c}\sum_i\eta_{b(i)}^c+\xi_Z^{2c}\tau_{\lambda,\omega}^{-c}\sum_b\eta_b^c\sum_l\omega_l^{-c}+\Big(\sum_{k:\delta_k>0}\delta_k\lambda_k^{-1}\Big)^c .
\]
The first term has conditional expectation at most $K_1^{2c}qM_c$. For the second, $\tau_{\lambda,\omega}^{-c}\le\lambda_e^{-c}+\varsigma_{\max}^{2c}\bar\omega^c$ and, given $(\lambda,\theta')$, $\eta$ is independent of $\omega$ with $\E[\eta_b^c\mid\lambda,\theta']\le M_c$, so that
\[
\E[\tau_{\lambda,\omega}^{-c}\eta_b^c\omega_l^{-c}\mid\lambda,\theta']\le M_c\big\{\lambda_e^{-c}\E[\omega_l^{-c}\mid\lambda,\theta']+\varsigma_{\max}^{2c}\E[\bar\omega^c\omega_l^{-c}\mid\lambda,\theta']\big\}.
\]
The two expectations are bounded by \eqref{eq:weights} and \eqref{eq:products} exactly as in the treatment of $V_1$, so the $\E'$-expectation of the second term is at most $A_{23}V_3'+A_{24}V_4'+C$. For the third, Jensen's inequality with respect to the law of $\lambda$ given the current state and the mean of the gamma full conditional of $\lambda_k$ give
\[
\E'\Big(\sum_{k:\delta_k>0}\delta_k\lambda_k^{-1}\Big)^c\le\Big(\sum_{k:\delta_k>0}\delta_k\frac{2b_k+\norm{D_{\eta',k}^{1/2}u_k'}^2}{2a_k+q_k-2}\Big)^c\le A_{22}V_2'+C,
\]
with $A_{22}=\{\max_{k:\delta_k>0}\delta_k/(2a_k+q_k-2)\}^c<1$
by \ref{C2}. Hence $\E'V_2\le A_{22}V_2'+A_{23}V_3'+A_{24}V_4'+L_2$.

\emph{The terms $V_5$ and $V_6$.} By \eqref{eq:weights}, \eqref{eq:etamoments} and \eqref{eq:lambdamoments},
\[
\E'V_5\le(|\cB|+N)(M_c+C_0)+\sum_b\kappa_b'2^{-c}\E'\big[(\textstyle\max_k\lambda_k)^c\big]\norm{u_b'}^{2c}+\sum_j\kappa_e'2^{-c}\zeta_e^c|r_j'|^{2c}\le A_{51}V_1'+A_{53}V_3'+L_5,
\]
since $\E'[(\max_k\lambda_k)^c]\le\sum_k\zeta_k^c$. By \ref{M5}, \eqref{eq:normalmoment} applied to each coordinate and $(\sum_jx_j)^c\le\sum_jx_j^c$, $\E'V_6\le L_6$.

\emph{Conclusion.} Collecting terms, $\E'v\le\rho_1\alpha_1V_1'+\rho_2\alpha_2V_2'+\rho_3\alpha_3V_3'+\rho_4\alpha_4V_4'+L$ with
\begin{align*}
\rho_1&=\bar\gamma+\frac{A_{51}}{\alpha_1},&\rho_2&=A_{22}+\frac{\alpha_1A_{12}}{\alpha_2},\\
\rho_3&=\gamma_e+\frac{\alpha_1A_{13}+\alpha_2A_{23}+A_{53}}{\alpha_3},&\rho_4&=A_{44}+\frac{\alpha_1A_{14}+\alpha_2A_{24}+\alpha_3A_{34}}{\alpha_4}.
\end{align*}
If $Z$ has full column rank, then $\Pi_Z=0$, $\cB_0=\cB$ and every $\delta_k=0$, and conversely $\delta_k=0$ for all $k$ forces $\mathcal N(Z)=\{0\}$; in that case $V_2$ is absent ($\alpha_2=0$, $A_{12}=A_{23}=A_{24}=0$), $\rho_2$ is omitted and $\bar\gamma=0$. If $r_Z=0$ and $q\ge1$, then $\Pi_Z=I$, $\cB_0=\emptyset$ and $\delta_k=q_k$, so that \ref{C2} reads $a_k>1$. Choosing $\alpha_1$, $\alpha_2$, $\alpha_3$ and $\alpha_4$ large enough in this order makes $\rho=\max(\rho_1,\rho_2,\rho_3,\rho_4)<1$, since $\bar\gamma$, $A_{22}$, $\gamma_e$ and $A_{44}$ are smaller than one; when $r_Z=0$, $A_{44}=0$. Because $V_5',V_6'\ge0$, \eqref{eq:drift} holds with this $\rho$ and some $L<\infty$. \qed

\subsection{Proofs of Lemma~\ref{lem:families}, the corollaries and Propositions~\ref{prop:uniform} and~\ref{prop:moments}}\label{sec:proof-cor}

\emph{Lemma~\ref{lem:families}.} (a) For $H_d=\Ga(d/2,d/2)$, $H^{(n)}_s=\Ga(A,\frac d2+s)$ with $A=\frac{d+n}2$, so $\E^{(n)}_s[\eta^{-c}]=\Gamma(A-c)\Gamma(A)^{-1}(\frac d2+s)^c$ for $c<A$ and $\kappa^{(n)}_{H_d}(c)=\Gamma(A-c)/\Gamma(A)$. For $H_\nu=\mathrm{Beta}(\nu,1)$ and $A=\nu+\frac n2$, $H^{(n)}_0=\mathrm{Beta}(A,1)$ and, for $s>0$, $H^{(n)}_s$ is the $\Ga(A,s)$ law truncated to $(0,1)$, so $\E^{(n)}_s[\eta^{-c}]=s^c\Gamma(A-c)P(A-c,s)/\{\Gamma(A)P(A,s)\}$, with $P$ the regularized lower incomplete gamma function, and $\kappa^{(n)}_{H_\nu}(c)=\Gamma(A-c)/\Gamma(A)$ because $P(x,s)\to1$ as $s\to\infty$. Both families have all positive moments. Since $x\mapsto\Gamma(x-c)/\Gamma(x)$ is decreasing on $(c,\infty)$, $R^{(n)}_H(c)$ decreases in the tail parameter. Finally, $R^{(n)}_H(c)=f(c)/f(0)$ with $f(c)=\Gamma(\frac n2+c)\Gamma(A-c)$, which is strictly log-convex on $(-\frac n2,A)$, since $(\log f)''(c)=\psi_1(\frac n2+c)+\psi_1(A-c)>0$ with $\psi_1$ the trigamma function, and symmetric about $c^*=\frac12(A-\frac n2)$, because $\frac n2+c$ and $A-c$ exchange under $c\mapsto2c^*-c$. Hence $f(c)<f(0)=f(2c^*)$ exactly for $c\in(0,2c^*)$, that is, $R^{(n)}_H(c)<1$ exactly when $0<c<A-\frac n2$. For $c\ge A$, $R^{(n)}_H(c)=\infty$: for every $s$ the density of $H^{(n)}_s$ is a positive constant times $\eta^{A-1}$ times a function bounded away from zero on $(0,\epsilon)$, so $\E^{(n)}_s[\eta^{-c}]\ge C\int_0^\epsilon\eta^{A-c-1}\,d\eta=\infty$. (b) The first family is equivalent to Lebesgue measure on $\R_+$, the second to Lebesgue measure on $(0,1)$. (c) For the contaminated normal law, $\E^{(n)}_s[\eta^{-c}]\le w_0^{-c}$, and for the point mass at one, $\E^{(n)}_s[\eta^{-c}]=1$. The tilted law of $\GIG(\varrho,\chi,\psi)$ is $\GIG(\varrho+\frac n2,\chi,\psi+2s)$, which exists under the stated conditions, and $\E[\eta^{-c}]=(\psi'/\chi)^{c/2}K_{\varrho'-c}(\sqrt{\chi\psi'})/K_{\varrho'}(\sqrt{\chi\psi'})$ for $\GIG(\varrho',\chi,\psi')$, with $K$ the modified Bessel function of the second kind; since $K_a(z)\sim\{\pi/(2z)\}^{1/2}e^{-z}$ as $z\to\infty$ for fixed $a$ \citep[formula 10.40.2]{DLMF}, the ratio of Bessel functions tends to one as $\psi'\to\infty$, so $\E^{(n)}_s[\eta^{-c}]=O(s^{c/2})$ and $\kappa^{(n)}_H(c)=0$. For $\psi=0$ the law is inverse gamma with shape $\alpha=-\varrho$, whose moment of order $c+\frac n2$ is finite exactly when $c+\frac n2<\alpha$. \qed

\emph{Corollary~\ref{cor:anydesign}.} Let $D_\gamma=\diag(\gamma_1,\dots,\gamma_q)$ with $\gamma_i>0$, $\tilde Z=ZD_\gamma^{-1}$, and for each $(i,d)$ let $\tilde H_{i,d}$ be the law of $\eta/\gamma_i^2$ when $\eta\sim H_{i,d}$. Consider the model with $Z$ and $H_{i,d}$ replaced by $\tilde Z$ and $\tilde H_{i,d}$, all other ingredients unchanged, and the bijection $\mathcal T(\lambda,\nu,\omega,d,\eta,\theta)=(\lambda,\nu,\omega,d,D_\gamma^{-2}\eta,(\beta,D_\gamma u))$. Since $\gamma_iu_i\mid\lambda,\eta\sim\N(0,(\lambda_{k(i)}\eta_i/\gamma_i^2)^{-1})$ and $\tilde ZD_\gamma u=Zu$, the joint law of $(\mathcal T(\cdot),Y)$ under the original model is the joint law of the parameters and $Y$ under the rescaled model, and each full conditional of the rescaled model at $\mathcal T(x)$ is the image of the corresponding full conditional of the original model at $x$: the residuals, hence the full conditionals of $\lambda_e$ and of $(\nu,\omega)$, are unchanged; the rates of the $\lambda_k$ involve $\eta_iu_i^2=(\eta_i/\gamma_i^2)(\gamma_iu_i)^2$; the tilting parameter of coordinate $i$ becomes $\gamma_i^2s_i$, $\cZ^{(1)}_{\tilde H_{i,d}}(\gamma_i^2s_i)=\gamma_i^{-1}\cZ^{(1)}_{H_{i,d}}(s_i)$, and the factors $\gamma_i^{-1}$ cancel in \eqref{eq:tailpost}; and the update of $\theta$ is Gaussian and the map is linear. Hence the rescaled chain started at $\mathcal T(x)$ has the law of $\mathcal T(\Phi)$ started at $x$, and both chains converge at the same rate in total variation. The rescaled model satisfies \ref{A0}, \ref{C1}, \ref{C2} and \ref{H3}, because ranks, errors and residuals are unchanged, and \ref{H1}, because $m_t(\tilde H_{i,d})=\gamma_i^{-2t}m_t(H_{i,d})$ and, since $\tilde H_{i,d}$ tilted at $s$ is the law of $\eta/\gamma_i^2$ with $\eta\sim(H_{i,d})^{(1)}_{s/\gamma_i^2}$, $\kappa_{\tilde H_{i,d}}(c)=\kappa_{H_{i,d}}(c)$, hence $\tilde R_j(c)=R_j(c)$. Only the projection changes, to the projection onto $D_\gamma\mathcal N(Z)$.
Now order the coordinates so that $J=\{1,\dots,m\}$, $m=q-r_Z$. Since the columns of $Z$ outside $J$ are linearly independent and span the column space of $Z$, $\mathcal N(Z)$ is the column space of a matrix with blocks $I_m$ and $A$. For $D_M=\diag(M1_m,1_{q-m})$, $D_M\mathcal N(Z)$ is the column space of the matrix with blocks $I_m$ and $A/M$, whose orthogonal projection tends to $\diag(1_m,0_{q-m})$ as $M\to\infty$. Hence $\sigma_j(c)\to1$ for $j\in J$ and $\sigma_j(c)\to0$ for $j\notin J$ after rescaling, and if $R_j(c)<1$ on $J$, \ref{H2} holds for the rescaled model when $M$ is large. \qed

\emph{Corollary~\ref{cor:families}.} By Lemma~\ref{lem:families}, the error laws, including the normal law, satisfy \ref{A0}, the error part of \ref{H1} for small $c$ ($c<\alpha-\frac12$ for the variance-gamma law), and \ref{H3} for small $c$. (a) The random effects satisfy \ref{A0} and \ref{H1} for small $c$, and $R_j(c)<1$ on any pivot set for small $c$, by Lemma~\ref{lem:families}; Corollary~\ref{cor:anydesign} applies. (b) In this model the prior precision of $u$ is block diagonal with blocks $\lambda_k\eta_b\Psi_k$, so Algorithm~\ref{alg:gibbs} uses this matrix in place of $\Lambda_{\lambda,\eta}$, the rate of $\lambda_k$ is $b_k+\frac12\sum_b\eta_bv_b^T\Psi_kv_b$, the sum being over the subjects of component $k$, and the tilting parameter of $\eta_b$ is $s_b=\frac12\lambda_kv_b^T\Psi_kv_b$. Let $\mathcal T$ replace $v_b$ by $\Psi_k^{1/2}v_b$ and leave the other parameters unchanged, and let the transformed design have blocks $Z^{[b]}\Psi_k^{-1/2}$. Since $v_b^T\Psi_kv_b=\norm{\Psi_k^{1/2}v_b}^2$ and $Z^{[b]}\Psi_k^{-1/2}\Psi_k^{1/2}v_b=Z^{[b]}v_b$, the residuals are unchanged and every full conditional of the transformed model at $\mathcal T(x)$ is the image under $\mathcal T$ of the corresponding full conditional at $x$; the update of $\theta$ is Gaussian and $\mathcal T$ is linear in $\theta$. As in the proof of Corollary~\ref{cor:anydesign}, the two chains converge at the same rate. The transformed model is an instance of model \eqref{eq:model-a}--\eqref{eq:model-c} with blocks given by the subjects, each contained in a single component, so \ref{A1} holds; the mixing laws are those of the original model with $n_b=n_0$, so \ref{A0} and \ref{H1} hold for small $c$ by Lemma~\ref{lem:families}. The transformation multiplies $Z$ on the right by an invertible matrix that is block diagonal with respect to the components, so the ranks in \ref{C1}--\ref{C2} are unchanged. Since the rows of different subjects are disjoint, $\mathcal N(Z)$ is the direct sum over subjects of the null spaces of the transformed $Z^{[b]}$, so $\Pi_Z$ is block diagonal, $F_{bb'}=0$ for $b\ne b'$ and $F_{bb}=\tr\Pi_b=\mathrm{nul}_b$, where $\Pi_b$ is the diagonal block. Thus $\sigma_b(c)=(\mathrm{nul}_b/n_0)^c\le1$, and \ref{H2} follows from $R_b(c)<1$, which holds for small $c$ by Lemma~\ref{lem:families}. (c) If $Z$ has full column rank, $\Pi_Z=0$, so $\cB_0=\cB$, \ref{A1} holds, $\delta_k=0$ for every $k$, and \ref{C2} and \ref{H2} are void; \ref{A0} and \ref{H1} hold for small $c$ by Lemma~\ref{lem:families}. In each case the finitely many conditions hold on a common interval $(0,c_0)$, and Theorem~\ref{thm:main} applies. \qed

\emph{Proposition~\ref{prop:uniform}.} Let $\alpha=a_e+\frac N2$, write $g_{\alpha,\varrho}$ for the density of $\Ga(\alpha,\varrho)$, and let $Z^*=\max_{\nu\in\cD_e}\cZ^{(1)}_{G_\nu}(0)<\infty$. We use four facts.

(i) For every $s\ge0$ and $\nu$, $(G_\nu)^{(1)}_s$ is stochastically smaller than $(G_\nu)^{(1)}_0$, by the proof of Lemma~\ref{lem:tilted}. Choose $M>0$ with $p_M:=\min_\nu(G_\nu)^{(1)}_0((0,M])>0$. Then $(G_\nu)^{(1)}_s((0,M])\ge p_M$ for all $s$ and $\nu$, so that, given $(\lambda_e,\beta)$ and whatever value of $\nu$ is drawn, $\max_j\omega_j\le M$ with probability at least $p_M^N$.

(ii) Lemma~\ref{lem:means}(a) holds with $W=X$, because the matrix $\tilde A$ of its proof, with row blocks $X$ and $\Sigma_\beta^{-1/2}$, has full column rank; hence $\norm{\E(\beta\mid\lambda_e,\omega)}\le K_1$, and $\Var(\beta\mid\lambda_e,\omega)\pe\Sigma_\beta$ because the conditional precision is $\lambda_eX^T\Omega X+\Sigma_\beta^{-1}$. By Chebyshev's inequality, $\beta$ lies in $B=\{\norm\beta\le\rho_B\}$, $\rho_B=K_1+(2\tr\Sigma_\beta)^{1/2}$, with conditional probability at least $\frac12$, for all $(\lambda_e,\omega)$. Let $R=\max_j(|y_j|+\norm{x_j}\rho_B)$, so that $|y_j-x_j^T\beta|\le R$ for $\beta\in B$.

(iii) For every $\varrho\ge b_e$, $\Ga(\alpha,\varrho)$ is stochastically smaller than $\Ga(\alpha,b_e)$. If, in addition, $\varrho\le\bar b$, then $g_{\alpha,\varrho}\ge(b_e/\bar b)^\alpha g_{\alpha,\bar b}$. The rate of the full conditional of $\lambda_e$ is at least $b_e$ in every state.

(iv) Given $(\lambda_e,\beta)$ with tilting parameters $s_j=\frac12\lambda_er_j^2$, the joint law of $(\nu,\omega)$ is\[\pi_e(\nu)\prod_j\omega_j^{1/2}e^{-s_j\omega_j}G_\nu(d\omega_j)\Big/\sum_{\nu'}\pi_e(\nu')\prod_j\cZ^{(1)}_{G_{\nu'}}(s_j),\]where the denominator is at most $(Z^*)^N$. If $s_j\le S$ for every $j$, the numerator is at least its value with every $s_j$ replaced by $S$, so the law is at least $c_SQ_S$, where $Q_S$ is the joint law of $(\nu,\omega)$ when every tilting parameter equals $S$ and $c_S=\sum_\nu\pi_e(\nu)\{\cZ^{(1)}_{G_\nu}(S)/Z^*\}^N>0$.

Fix $L>0$ and let $\bar b=b_e+\frac12NMR^2$ and $S=\frac12LR^2$. For the order $\lambda_e$, $(\nu,\omega)$, $\beta$, the marginal chain is $(\omega,\beta)$; let $\mathsf D=(0,M]^N\times B$. From any state, $\omega\in(0,M]^N$ with probability at least $p_M^N$ by (i), and then $\beta\in B$ with probability at least $\frac12$ by (ii), so that $P_m(x,\mathsf D)\ge\frac12p_M^N$ for every $x$. From $x'\in\mathsf D$, the rate of the full conditional of $\lambda_e$ lies in $[b_e,\bar b]$, so its law is at least $(b_e/\bar b)^\alpha\Ga(\alpha,\bar b)$ by (iii); on $\{\lambda_e\le L\}$, every $s_j\le S$, so the law of $(\nu,\omega)$ is at least $c_SQ_S$ by (iv); and $\beta$ is then drawn from its full conditional, which does not depend on $x'$. Hence $P_m(x',\cdot)\ge\varepsilon_2q$ for $x'\in\mathsf D$, with $\varepsilon_2=(b_e/\bar b)^\alpha\Ga(\alpha,\bar b)((0,L])c_S$ and $q$ the law of $(\omega,\beta)$ obtained by drawing $\lambda_e$ from $\Ga(\alpha,\bar b)$ conditioned on $(0,L]$, then $(\nu,\omega)$ from $Q_S$, then $\beta$ from its full conditional. Therefore, for every $x$,
\[
P_m^2(x,\cdot)\ge\int_{\mathsf D}P_m(x,dz)\,P_m(z,\cdot)\ge\tfrac12p_M^N\varepsilon_2\,q,
\]
the whole state space is small, and the marginal chain is uniformly ergodic, with $\norm{P_m^n(x,\cdot)-\pi_m}_{\mathrm{TV}}\le(1-\frac12p_M^N\varepsilon_2)^{\lfloor n/2\rfloor}$ \citep[Theorem~8]{robe:rose:2004}. The transfer argument at the end of Appendix~\ref{app:topology}, now with a constant that does not depend on the state, gives uniform ergodicity of the full chain. For the order $(\nu,\omega)$, $\lambda_e$, $\beta$, the marginal chain is $(\lambda_e,\beta)$; let $\mathsf D'=(0,L]\times B$. From any state, $\lambda_e\le L$ with probability at least $\Ga(\alpha,b_e)((0,L])$ by (iii), and then $\beta\in B$ with probability at least $\frac12$ by (ii). From $x'\in\mathsf D'$, the law of $(\nu,\omega)$ is at least $c_SQ_S$ by (iv), and $Q_S((0,M]^N)\ge p_M^N$ by (i); on $\{\omega\in(0,M]^N\}$ the rate of $\lambda_e$ lies in $[b_e,\bar b]$, so its law is at least $(b_e/\bar b)^\alpha\Ga(\alpha,\bar b)$; and $\beta$ is drawn from its full conditional. Let $q'$ be the law of $(\lambda_e,\beta)$ obtained by drawing $(\nu,\omega)$ from $Q_S$ conditional on $\max_j\omega_j\le M$, then $\lambda_e$ from $\Ga(\alpha,\bar b)$, and finally $\beta$ from its full conditional. Then $P_m(x',\cdot)\ge\varepsilon_2'q'$ for $x'\in\mathsf D'$, with $\varepsilon_2'=c_Sp_M^N(b_e/\bar b)^\alpha$, and the same two-step bound follows, $P_m^2(x,\cdot)\ge\frac12\Ga(\alpha,b_e)((0,L])\,\varepsilon_2'\,q'$ for every $x$. Hence the marginal chain $(\lambda_e,\beta)$ is uniformly ergodic by the same theorem; and since the next full state is generated from the current $(\lambda_e,\beta)$ by a fixed kernel, the transfer argument of Appendix~\ref{app:topology} applies in the same way and gives uniform ergodicity of the full chain. \qed

\emph{Proposition~\ref{prop:moments}.} Since $p(y\mid\beta,u,\lambda_e,\omega)\le(\lambda_e/2\pi)^{N/2}\prod_j\omega_j^{1/2}$, for every non-negative function $F$ of the parameters,
\[
\E_\pi[F]\le\frac{(2\pi)^{-N/2}}{m(y)}\,\E_{\mathrm{prior}}\Big[\lambda_e^{N/2}\prod_j\omega_j^{1/2}F\Big],
\]
where $m(y)>0$ is the marginal likelihood. Under the prior, $(\nu,\omega)$ is independent of $(\beta,\lambda_e,\lambda_1,\dots,\lambda_K)$ and $\E[\prod_j\omega_j^{1/2}]\le\max_\nu m_{1/2}(G_\nu)^N$. Taking $F=\norm\beta^m$, $|\log\lambda_e|^m$ or $|\log\lambda_k|^m$, the right-hand side is finite because $\beta$ is normal and the precisions are independent gamma variables under the prior. \qed

\emph{Batch means.} The following lemma gives the strong consistency of the batch-means estimator used in Section~\ref{sec:moments}. For a sequence $\xi_1,\xi_2,\dots$ in $\R^m$ and $n\ge1$, let $b_n=\lfloor n^{t_b}\rfloor$, $a_n=\lfloor n/b_n\rfloor$, let $\bar\xi_{k}$, $k=1,\dots,a_n$, be the mean of $\xi_{(k-1)b_n+1},\dots,\xi_{kb_n}$, and $\bar\xi$ the mean of $\bar\xi_1,\dots,\bar\xi_{a_n}$. Whenever $a_n\ge2$, which holds for all sufficiently large $n$, define the batch-means estimator by
\[
\hat\Sigma_n=\frac{b_n}{a_n-1}\sum_{k=1}^{a_n}(\bar\xi_k-\bar\xi)(\bar\xi_k-\bar\xi)^T .
\]

\begin{lemma}\label{lem:bm}
Let $S_k=\sum_{i\le k}(\xi_i-\mu)$ for some $\mu\in\R^m$, and suppose that, on some probability space, there are an $m\times m$ matrix $L$, a standard Brownian motion $B$ in $\R^m$ and an almost surely finite random variable $D$ such that $\norm{S_k-LB(k)}\le D\psi(k)$ for all $k\ge1$, with $\psi(k)=k^{1/4}(1+\log k)$. Then, for every $t_b\in(\frac12,1)$, $\hat\Sigma_n\to\Sigma=LL^T$ almost surely.
\end{lemma}

Theorem~2 of \citet{bane:vats:2024} states its conclusion as $\norm{S_n-LB(n)}=O(n^{1/4}\log n)$ with probability one as $n\to\infty$; that is, the bound of the assumption holds for $k\ge k_0$, with $k_0$ and $D$ almost surely finite random variables. It then holds for all $k\ge1$ after replacing $D$ by $\max\{D,\max_{k<k_0}\norm{S_k-LB(k)}\}$, because $\psi\ge1$.

\begin{proof}
The probability of the event $\{\hat\Sigma_n\to\Sigma\}$ depends only on the law of the sequence $(\xi_i)$, so it suffices to argue on the probability space of the assumption. Fix $n$ and write $b=b_n$, $a=a_n$. Let $U_k=b^{-1/2}(S_{kb}-S_{(k-1)b})$ and $Z_k=b^{-1/2}L\{B(kb)-B((k-1)b)\}$, $k=1,\dots,a$, with means $\bar U$ and $\bar Z$. Then $\bar\xi_k-\bar\xi=b^{-1/2}(U_k-\bar U)$, so that $\hat\Sigma_n=(a-1)^{-1}\sum_k(U_k-\bar U)(U_k-\bar U)^T$; let $\tilde\Sigma_n=(a-1)^{-1}\sum_k(Z_k-\bar Z)(Z_k-\bar Z)^T$.

\emph{Step 1.} Let $\delta_k=U_k-Z_k$. Since $kb\le n$ and $\psi$ is nondecreasing, $\norm{\delta_k}\le\epsilon_n:=2D\psi(n)b^{-1/2}$, and hence $\norm{\delta_k-\bar\delta}\le2\epsilon_n$. Expanding $U_k-\bar U=(Z_k-\bar Z)+(\delta_k-\bar\delta)$ and using the Cauchy--Schwarz inequality, $\sum_k\norm{Z_k-\bar Z}\le a^{1/2}\{(a-1)\tr\tilde\Sigma_n\}^{1/2}$, we obtain
\[
\norm{\hat\Sigma_n-\tilde\Sigma_n}\le\frac1{a-1}\sum_{k=1}^a\bigl\{2\norm{Z_k-\bar Z}\,\norm{\delta_k-\bar\delta}+\norm{\delta_k-\bar\delta}^2\bigr\}
\le4\epsilon_n\Bigl(\frac{a}{a-1}\Bigr)^{1/2}(\tr\tilde\Sigma_n)^{1/2}+\frac{4a}{a-1}\,\epsilon_n^2 .
\]
Since $b_n\ge n^{t_b}/2$ for $n\ge2$, $\epsilon_n=O\{n^{1/4-t_b/2}(1+\log n)\}\to0$ almost surely, because $t_b>\frac12$.

\emph{Step 2.} For fixed $n$, $Z_1,\dots,Z_a$ are independent $\N_m(0,\Sigma)$ vectors, so for every $v\in\R^m$ with $v^T\Sigma v>0$, $(a-1)v^T\tilde\Sigma_nv/(v^T\Sigma v)$ has the $\chi^2_{a-1}$ law. By inequalities (4.3) and (4.4) of \citet{laur:mass:2000}, which follow from their Lemma~1, with $D=a-1$ and $x=(a-1)^{1/2}$,
\[
\Pr\Bigl\{\Bigl|\frac{v^T\tilde\Sigma_nv}{v^T\Sigma v}-1\Bigr|>2(a_n-1)^{-1/4}+2(a_n-1)^{-1/2}\Bigr\}\le2\exp\{-(a_n-1)^{1/2}\}.
\]
Since $a_n\ge n^{1-t_b}-1$, these probabilities are summable in $n$, and by the Borel--Cantelli lemma $v^T\tilde\Sigma_nv\to v^T\Sigma v$ almost surely; this also holds, trivially, when $v^T\Sigma v=0$. Applying this to the vectors $e_i$ and $e_i+e_j$ of the canonical basis, and using $2\tilde\Sigma_{n,ij}=(e_i+e_j)^T\tilde\Sigma_n(e_i+e_j)-\tilde\Sigma_{n,ii}-\tilde\Sigma_{n,jj}$, we get $\tilde\Sigma_n\to\Sigma$ almost surely.

By Step 2, $\tr\tilde\Sigma_n$ is bounded almost surely, so the bound of Step 1 tends to zero, and $\hat\Sigma_n\to\Sigma$ almost surely.
\end{proof}

\section{Simulation study}\label{sec:sim}

The simulation study has two aims. The first is to assess the finite-run calibration of the Monte Carlo intervals that Theorem~\ref{thm:main} justifies, including when the degrees of freedom are at most two and for designs in which the error and random-effect weights compete for little information. The second is to examine inference on the fixed effects under contamination, which is the reason the heavy-tailed models are fitted. Throughout, we label the four combinations of error and random-effect laws as A (normal errors, normal random effects), B (normal errors, Student-$t$ random effects), C (Student-$t$ errors, normal random effects) and D (Student-$t$ errors, Student-$t$ random effects); unknown degrees of freedom have uniform priors on finite grids.

\subsection{Reliability of Monte Carlo standard errors}\label{sec:sim-mcse}

\paragraph{Design.} We generated data from $y_{ij}=\beta_1+\beta_2t_{ij}+u_i+e_{ij}$ with $m=40$ subjects, $n_i\in\{2,6\}$ observations per subject, $t_{ij}\sim\mathrm{U}(0,1)$, $\beta=(1,0.5)$, Student-$t_3$ random intercepts with scale $1$ and errors $e_{ij}=0.5\,\varepsilon_{ij}$, with $\varepsilon_{ij}$ Cauchy, Student-$t_3$ or normal ($\nu_0=1,3,\infty$). One data set was generated per configuration. We fitted model D, with both degrees of freedom unknown on the grid $\{1,1.5,2,3,4,6,10,20,50\}$, and the priors $\beta\sim\N_2(0,1000I)$ and $\lambda_e,\lambda_1\sim\Ga(1,0.1)$. Since $Z$ has full column rank, Corollary~\ref{cor:families}(c) applies. The grid includes $\nu=1$, for which \ref{H3} holds exactly when $c<\frac12$ (Lemma~\ref{lem:families}). For each configuration a reference run of $5\times10^5$ iterations gave the posterior means of $g=(\beta_1,\beta_2,\log\sigma_e,\log\sigma_1)$ and of the indicator $\mathbf 1\{\nu\le2\}$, with Monte Carlo standard errors at most $0.004$. For each of $100$ chains, started from dispersed values, we discarded $1{,}000$ burn-in iterations and retained the $20{,}000$ subsequent draws, and computed for each chain the $95\%$ batch-means interval for each posterior mean, with batch size $\lfloor n^{0.6}\rfloor=380$, and the joint confidence region for $g$ with the threshold $p_g(a_n-1)F_{p_g,a_n-p_g}(0.95)/(a_n-p_g)$, where $a_n=52$ is the number of batches and $p_g=4$ the dimension of $g$.

A seventh configuration combines error weights, shared random-effect weights and a rank-deficient design: random intercepts and slopes $v_i=(v_{i1},v_{i2})$ that share one weight, $v_i\mid\lambda_1,\eta_i\sim\N_2(0,(\lambda_1\eta_i)^{-1}I_2)$ with $\eta_i\sim\Ga(d/2,d/2)$, $m=40$ subjects of which ten are observed once and the others between two and six times, $t_{ij}\sim\mathrm{U}(0.1,1)$, bivariate Student-$t_3$ random effects with scale $0.5$ and errors $0.3\,\varepsilon_{ij}$ with $\varepsilon_{ij}$ Student-$t_2$. Here $r_Z=70<q=80$, every subject observed once has $\mathrm{nul}_b=1$, and with $d_{\min}=1$ the condition of Corollary~\ref{cor:families}(b), $R^{(2)}_{H_1}(c)2^{-c}=\Gamma(c+1)\Gamma(\frac32-c)/\{\Gamma(\frac32)2^c\}<1$, holds exactly for $c<1$, while the error grid requires $c<\frac12$ in \ref{H3}; both hold for $c\in(0,\frac12)$. Here $N=133$, so \ref{C1} reads $133>70$, and \ref{C2} reads $80>\delta_1=10$. The fitted model has a common scale and a shared weight, with both degrees of freedom unknown on the grid above.

\begin{table}[t]
\centering\footnotesize\setlength{\tabcolsep}{3.5pt}
\caption{Reliability of batch-means Monte Carlo standard errors for the Gibbs sampler with Student-$t$ errors and random intercepts, both degrees of freedom unknown. $\nu_0$: true error degrees of freedom; $n_i$: observations per subject. ESS/$n$: median over $100$ chains of the multivariate effective sample size per iteration of $g$, and of the univariate one for $\log\sigma_e$ and $\log\sigma_1$. Coverage: proportion of the $100$ chains whose $95\%$ batch-means interval (marginal) or region (joint, for $g$) contains the reference value; the Monte Carlo standard error of a coverage of $0.95$ is $0.022$. The last column is the reference value of $\Pr(\nu\le2\mid y)$; ``--'' marks an indicator constant along the chains. $^*$Rank-deficient design with bivariate Student-$t$ random intercepts and slopes sharing one weight per subject, ten subjects observed once.}\label{tab:mcse}
\begin{tabular}{rrcccccccccc}
\toprule
&&\multicolumn{3}{c}{ESS/$n$}&\multicolumn{6}{c}{Coverage}&\\
\cmidrule(lr){3-5}\cmidrule(lr){6-11}
$\nu_0$ & $n_i$ & $g$ & $\log\sigma_e$ & $\log\sigma_1$ & $\beta_1$ & $\beta_2$ & $\log\sigma_e$ & $\log\sigma_1$ & $\mathbf 1\{\nu\le2\}$ & joint & $\Pr(\nu\le2\mid y)$\\
\midrule
1 & 2 & 0.11 & 0.026 & 0.024 & 0.97 & 0.93 & 0.95 & 0.96 & 0.94 & 0.98 & 1.00\\
1 & 6 & 0.18 & 0.107 & 0.084 & 0.93 & 0.92 & 0.97 & 0.91 & -- & 0.96 & 1.00\\
3 & 2 & 0.18 & 0.060 & 0.062 & 0.95 & 0.95 & 0.93 & 0.94 & 0.93 & 0.93 & 0.19\\
3 & 6 & 0.23 & 0.108 & 0.091 & 0.99 & 0.98 & 0.91 & 0.94 & 0.90 & 0.95 & 0.17\\
$\infty$ & 2 & 0.22 & 0.059 & 0.115 & 0.90 & 0.97 & 0.95 & 0.94 & 0.96 & 0.89 & 0.10\\
$\infty$ & 6 & 0.36 & 0.311 & 0.111 & 0.95 & 0.94 & 0.93 & 0.92 & -- & 0.92 & 0.00\\
\addlinespace
2 & 1--6$^*$ & 0.14 & 0.057 & 0.032 & 0.97 & 0.94 & 0.94 & 0.94 & 0.94 & 0.97 & 0.44\\
\bottomrule
\end{tabular}
\end{table}

\paragraph{Results.} Table~\ref{tab:mcse} shows coverages between $0.90$ and $0.99$ for the marginal intervals and between $0.89$ and $0.98$ for the joint region, including the configurations with Cauchy errors, where the posterior of $\nu$ concentrates on $\nu\le2$, and the rank-deficient configuration, where all coverages are between $0.94$ and $0.97$. The lowest values, $0.89$ to $0.91$, are about two to three Monte Carlo standard errors below $0.95$ and occur for several quantities, not only for the slowly mixing scale parameters. Geometric ergodicity guarantees the asymptotic validity of the intervals and does not exclude such deviations at finite run lengths \citep{vats:fleg:jone:2019}. Each configuration uses one data set, so the $100$ chains measure Monte Carlo variability given the data, not sampling variability.

The effective sample size of the scale parameters depends on the design, most clearly with Cauchy errors: with two observations per subject and Cauchy errors the effective sample size per iteration of $\log\sigma_e$ and $\log\sigma_1$ is about $0.025$, against $0.35$ to $0.39$ for the regression coefficients (not shown in the table). With two observations per subject a large residual can be attributed either to the error or to the random effect, and the two sets of weights compete for that information. This competition is a likely source of the high autocorrelation of the scale parameters. The multivariate effective sample size, about $0.1$ in that configuration, does not ensure a given Monte Carlo precision for each component, so the scale parameters should be monitored individually. The posterior of the error degrees of freedom reflects the heavy tails: with Cauchy errors $\Pr(\nu\le2\mid y)=1.00$, against $0.33$ a priori.

\subsection{Inference on the fixed effects under contamination}\label{sec:sim-robust}

\paragraph{Design.} We generated $200$ data sets from a two-group longitudinal design with $m=50$ subjects ($25$ per group), $n_i=5$ observations at $t=0,0.25,\dots,1$, $y_{ij}=\beta_1+\beta_2t_{ij}+\beta_3g_i+\beta_4g_it_{ij}+u_i+e_{ij}$, $g_i$ the group indicator, $\beta=(1,0.5,0,-0.5)$, and normal random intercepts and errors with standard deviation $0.5$, under four scenarios: no contamination; outlying observations, each error having standard deviation $2.5$ with probability $0.1$; outlying subjects, each random intercept having standard deviation $2.5$ with probability $0.1$; and both. We fitted models A to D, with the degrees of freedom unknown on $\{1,2,3,4,6,10,20,50,100\}$ (prior probability $0.44$ of $\{\nu\le4\}$) and the priors of Section~\ref{sec:sim-mcse}, with one chain of $6{,}000$ iterations ($1{,}000$ discarded) per fit. Contaminated normal laws are not in any of the fitted families, so all four models are misspecified under contamination.

\begin{table}[t]
\centering\footnotesize\setlength{\tabcolsep}{4pt}
\caption{Inference on the fixed effects over $200$ data sets per scenario: bias and root mean squared error (RMSE), both $\times100$, of the posterior mean, and coverage and mean length of the $95\%$ credible interval, for the difference in slopes $\beta_4$ and the group difference at $t=0$, $\beta_3$; median effective sample size per iteration of $\beta_4$. Models: A normal/normal, B normal errors/$t$ random effects, C $t$ errors/normal random effects, D $t$/$t$.}\label{tab:robust}
\begin{tabular}{llrrccrcc}
\toprule
&&\multicolumn{4}{c}{$\beta_4$}&\multicolumn{2}{c}{$\beta_3$}&\\
\cmidrule(lr){3-6}\cmidrule(lr){7-8}
Contamination & Model & Bias & RMSE & Coverage & Length & RMSE & Coverage & ESS/$n$\\
\midrule
None & A & -1.5 & 18.0 & 0.945 & 0.70 & 19.3 & 0.930 & 1.05\\
 & B & -1.5 & 17.9 & 0.950 & 0.70 & 19.5 & 0.930 & 1.03\\
 & C & -1.6 & 18.0 & 0.935 & 0.70 & 19.3 & 0.930 & 0.86\\
 & D & -1.6 & 18.1 & 0.940 & 0.70 & 19.5 & 0.935 & 0.87\\
\addlinespace
Observations & A & 3.3 & 32.9 & 0.945 & 1.29 & 25.3 & 0.955 & 1.05\\
 & B & 3.2 & 32.9 & 0.945 & 1.29 & 25.0 & 0.955 & 1.00\\
 & C & -0.4 & 21.7 & 0.955 & 0.83 & 20.2 & 0.925 & 0.42\\
 & D & -0.4 & 21.8 & 0.950 & 0.83 & 20.3 & 0.930 & 0.44\\
\addlinespace
Subjects & A & -2.6 & 19.3 & 0.910 & 0.71 & 26.5 & 0.975 & 1.05\\
 & B & -2.6 & 19.3 & 0.905 & 0.71 & 18.9 & 0.955 & 1.00\\
 & C & -2.7 & 19.3 & 0.925 & 0.70 & 26.5 & 0.975 & 0.84\\
 & D & -2.7 & 19.3 & 0.920 & 0.71 & 18.8 & 0.955 & 0.90\\
\addlinespace
Both & A & -3.8 & 31.1 & 0.975 & 1.29 & 32.0 & 0.965 & 1.05\\
 & B & -3.9 & 31.1 & 0.975 & 1.29 & 25.2 & 0.970 & 1.04\\
 & C & -1.7 & 21.1 & 0.935 & 0.84 & 27.1 & 0.970 & 0.42\\
 & D & -1.9 & 20.9 & 0.935 & 0.84 & 20.5 & 0.960 & 0.41\\
\bottomrule
\end{tabular}
\end{table}

\paragraph{Results.} Table~\ref{tab:robust} summarizes the results. Without contamination the four models give similar inference: the RMSE of $\beta_4$ is $18$ in all of them, coverage is close to $0.95$, and the posterior of the error degrees of freedom puts probability $0.02$ on $\{\nu\le4\}$, so that no material loss of precision of the robust models with respect to the normal one was apparent in this scenario. Outlying observations inflate the RMSE of the difference in slopes from $18$ to $33$ under normal errors, and Student-$t$ errors reduce it to $22$, with intervals one third shorter and coverage still close to $0.95$; the posterior mean weight of the contaminated observations is $0.44$, against $1.06$ for the others, and $\Pr(\nu\le4\mid y)$ is $1.00$. Outlying subjects affect mainly the group difference at baseline, $\beta_3$, whose RMSE rises from $19$ to $27$ under normal random effects and returns to $19$ with Student-$t$ random effects; changing the error distribution had little effect in this scenario, and the posterior probability of $\{d\le4\}$ is about $0.8$. In that scenario the coverage of the interval for $\beta_4$ is between $0.905$ and $0.925$ in the four models, somewhat below the nominal level. With both kinds of outliers, model D, with heavy tails at both levels, is the only one with small RMSE for both parameters. The error weights reduce sampling efficiency: for the models with Student-$t$ errors, the effective sample size per iteration of $\beta_4$ drops from about $0.86$ to about $0.42$ when outlying observations are present.

\section{Applications}\label{sec:app}

Two data sets illustrate how the conditions are checked and how the output is analysed.

\subsection{Orthodontic growth data}\label{sec:ortho}

The orthodontic data of \citet{PotthoffRoy1964}, distributed with the R package \texttt{nlme}, contain the distance (mm) from the pituitary to the pterygomaxillary fissure measured at ages $8$, $10$, $12$ and $14$ years on $16$ boys and $11$ girls, $N=108$. \citet{Pinheiro2001} used them to illustrate robust linear mixed models, with a model in which the errors and the random effects of a child share one weight, and identified two boys, M09 and M13, with outlying measurements. We take as fixed effects an intercept, the indicator of a girl, $t=\text{age}-11$ and its interaction with the indicator ($p=4$), so that $\beta_3$ is the growth rate of boys and $\beta_4$ the difference between the rates of girls and boys. Each child has a random intercept and a random slope in $t$, with separate scales ($K=2$, $q=54$). We fit models A to D of Section~\ref{sec:sim}; in B and D the random effects are bivariate Student-$t$, the intercept and the slope of a child sharing one weight. The degrees of freedom $\nu$ of the errors and $d$ of the random effects are unknown, with independent uniform priors on $\{1,1.5,2,2.5,3,4,5,6,8,10,15,20,30,50,100\}$. The other priors are $\beta\sim\N_4(0,1000I)$, $\lambda_e\sim\Ga(1,0.1)$, $\lambda_1\sim\Ga(1,0.1)$ for the intercepts and $\lambda_2\sim\Ga(1,0.1/\overline{t^2})$ for the slopes, where $\overline{t^2}=5$, which makes the prior on the scale of the random effects invariant to the unit of time.

\paragraph{The conditions.} Each child has four measurements at distinct ages, so $Z$ has full column rank, $r_Z=q=54$, and \ref{C1} reads $2a_e+N-2=108>54$. In models B and D the weight of a child is shared by an intercept and a slope with different scales; this is allowed by \ref{A1} because $\cB_0=\cB$, and Corollary~\ref{cor:families}(c) gives geometric ergodicity of the four samplers. For $\nu_{\min}=1$, \ref{H3} holds for $c<\frac12$ (Remark~\ref{rem:c}).

\paragraph{Output analysis.} For each model we ran four chains of $30{,}000$ iterations from dispersed starting values and discarded the first $5{,}000$, monitoring $g=(\beta^T,\log\sigma_e,\log\sigma_1,\log\sigma_2)^T$, which has posterior moments of all orders by Proposition~\ref{prop:moments}. The multivariate effective sample size per iteration was between $0.53$ and $0.70$ for model A, $0.36$ and $0.41$ for B, $0.34$ and $0.46$ for C and $0.28$ and $0.31$ for D; the split $\hat R$ over the eight half-chains was at most $1.0009$, and the largest Monte Carlo standard error of a component of $g$ was $0.011$. The scale of the random slopes mixed most slowly, with an effective sample size per iteration between $0.06$ and $0.08$ in all models, the Gaussian one included, so that its Monte Carlo standard error, and not the multivariate summary, determines the run length. A chain of model D took about $40$ seconds.

\paragraph{Model comparison.} The likelihood of a child's measurements, with the random intercept and slope integrated out, was computed by two-dimensional Gauss--Legendre quadrature with $64$ nodes per dimension after the change of variables $x=x_0+h\tan\phi$ in each coordinate, with $x_0$ and $h$ the conditional mean and twice the conditional standard deviation of the random effect under a normal approximation. On the log scale it agrees with $200$ nodes per dimension to $2\times10^{-7}$ over the parameter values we checked, including $\nu=d=1$, and with adaptive integration to $2\times10^{-9}$ for a child with outlying measurements. From it we computed WAIC and LPML with the child as the unit, and standard errors of WAIC and of WAIC differences from the child-level contributions \citep{vehtari:gelman:gabry:2017}.

\begin{table}[t]
\centering\footnotesize\setlength{\tabcolsep}{4pt}
\caption{Orthodontic data: model comparison and posterior summaries. Standard errors in parentheses; $\Delta$WAIC is the difference relative to model A. Posterior means with 95\% intervals for the growth rate of boys ($\beta_3$, mm per year) and the difference between girls and boys ($\beta_4$); $\sigma_e$ is the posterior mean of the error scale.}\label{tab:ortho}
\begin{tabular}{llrrrccc}
\toprule
Model & Errors / effects & WAIC & $\Delta$WAIC & LPML & $\beta_3$ & $\beta_4$ & $\sigma_e$\\
\midrule
A & normal / normal & 447.1 (32.3) & 0 & $-225.3$ & $0.78\ (0.62,0.95)$ & $-0.31\ (-0.57,-0.04)$ & 1.32\\
B & normal / biv.~$t$ & 448.4 (33.4) & 1.3 (2.4) & $-225.9$ & $0.77\ (0.59,0.94)$ & $-0.29\ (-0.56,-0.02)$ & 1.30\\
C & $t$ / normal & 424.8 (23.1) & $-22.3$ (13.0) & $-212.6$ & $0.70\ (0.55,0.85)$ & $-0.23\ (-0.45,-0.02)$ & 0.74\\
D & $t$ / biv.~$t$ & 426.0 (23.1) & $-21.0$ (13.1) & $-213.3$ & $0.70\ (0.54,0.85)$ & $-0.23\ (-0.45,-0.01)$ & 0.75\\
\bottomrule
\end{tabular}
\end{table}

\paragraph{Results.} Table~\ref{tab:ortho} summarizes the fits. With Student-$t$ errors WAIC is lower by $22.3$ units, with a standard error of $13.0$, so the difference is less than two standard errors, and LPML is higher by $12.7$ units. Two children account for most of the difference: M09 contributes $11.3$ units and M13 $4.7$. Under model C the three measurements with the smallest posterior mean weights are M09 at age $12$ ($0.07$), M13 at age $8$ ($0.07$) and M09 at age $10$ ($0.22$), in the two children identified by \citet{Pinheiro2001}, and only three others have weights below $0.5$. The posterior of the error degrees of freedom has median $2.5$, $\Pr(\nu\le4\mid y)=0.89$ against $0.40$ a priori, and $\Pr(\nu\le2\mid y)=0.27$: a quarter of the posterior mass lies on values to which the argument with squared residuals ($c=1$) does not apply. The data give no evidence of improvement from heavy-tailed random effects: the WAIC of B exceeds that of A by $1.3$ units (standard error $2.4$) and that of D exceeds that of C by $1.2$, and in model D the posterior of $d$ has median $10$ and $\Pr(d\le4\mid y)=0.23$, against $0.40$ a priori. Downweighting the outlying measurements shifts the estimated growth rates: the rate of boys decreases from $0.78$ to $0.70$ mm per year and the absolute difference between girls and boys from $0.31$ to $0.23$, with narrower intervals. The error scale decreases from $1.32$ to $0.74$, although under Student-$t$ errors it is a scale parameter and not a standard deviation.

\subsection{Longitudinal \texorpdfstring{$\beta$}{beta}-HCG data}\label{sec:bhcg}

The second data set consists of $N=375$ measurements of $\log_{10}\beta$-HCG on 173 women attending a fertility clinic \citep{MarshallBaron2000}, 124 with a normal pregnancy and 49 with an abnormal outcome, with fixed effects for the intercept, time $t$ in weeks, $t^2$, the group indicator and its interaction with time ($p=5$); $\beta_4$ is the group difference at $t=0$. For simplicity we use random intercepts with group-specific scales ($K=2$; $Z$ is the subject indicator matrix, of full column rank) and fit models A to D of Section~\ref{sec:sim}. The error degrees of freedom and the group-specific random-effect degrees of freedom are unknown, with independent uniform priors on $\{2,2.5,3,4,5,6,8,10,15,20,30,50,100\}$, under which $\Pr(\cdot\le4)=0.31$; the other priors are $\beta\sim\N_5(0,1000I)$ and $\lambda_e,\lambda_1,\lambda_2\sim\Ga(1,0.1)$. Condition \ref{C1} reads $375>173$, and Corollary~\ref{cor:families}(c) gives geometric ergodicity for the four models. Four chains of $30{,}000$ iterations each ($5{,}000$ discarded) gave multivariate effective sample sizes per iteration between $0.67$ and $0.78$ for model A, $0.50$ and $0.53$ for B, $0.28$ and $0.32$ for C, and $0.26$ and $0.29$ for D, largest Monte Carlo standard errors of $0.005$ and split $\hat R\le1.0007$. The likelihood of a woman's measurements, with the random intercept integrated out, was computed by Gauss--Legendre quadrature after the change of variables $u=u_0+h\tan\phi$, with a centre $u_0$ and a scale $h$ taken from the conditional normal approximation, which agrees with adaptive integration to $3\times10^{-14}$ on the log scale.

\begin{table}[t]
\centering\footnotesize\setlength{\tabcolsep}{4pt}
\caption{$\beta$-HCG data, random intercepts with group-specific scales: model comparison and posterior summaries. Standard errors in parentheses; $\Delta$WAIC is the difference relative to model A. Posterior means with 95\% intervals for $\beta_4$ (group difference at $t=0$) and $\beta_4+4\beta_5$ (at $t=4$ weeks).}\label{tab:bhcg}
\begin{tabular}{llrrrcc}
\toprule
Model & Errors / effects & WAIC & $\Delta$WAIC & LPML & $\beta_4$ & $\beta_4+4\beta_5$\\
\midrule
A & normal / normal & 465.4 (41.4) & 0 & $-232.7$ & $0.19\ (-0.15,0.53)$ & $-0.49\ (-0.70,-0.29)$\\
B & normal / $t$ & 466.8 (41.6) & 1.4 (1.6) & $-233.4$ & $0.23\ (-0.12,0.57)$ & $-0.46\ (-0.67,-0.25)$\\
C & $t$ / normal & 453.6 (43.2) & $-11.8$ (13.9) & $-226.7$ & $0.17\ (-0.17,0.50)$ & $-0.47\ (-0.68,-0.26)$\\
D & $t$ / $t$ & 455.3 (43.4) & $-10.1$ (14.1) & $-227.6$ & $0.20\ (-0.14,0.55)$ & $-0.43\ (-0.65,-0.22)$\\
\bottomrule
\end{tabular}
\end{table}

Table~\ref{tab:bhcg} summarizes the fits. The models with Student-$t$ errors have the smallest WAIC and the largest LPML, although the difference between C and A, $11.8$ units, is of the order of its standard error, $13.9$; three women contribute $8.7$ units of it. The evidence for heavy-tailed errors rests mainly on the posterior of the error degrees of freedom, which in model C has median $3$ and $\Pr(\nu\le4\mid y)=0.78$, against a prior value of $0.31$, and puts probability below $0.001$ on $\nu\ge30$, against $0.23$ a priori. Under model C, 23 measurements from 22 women have posterior mean weight below $0.5$, the smallest being $0.10$. The data give no evidence of improvement from heavy-tailed random effects with either error model: the WAIC of B exceeds that of A by $1.4$ units (standard error $1.6$) and that of D exceeds that of C by $1.7$ ($1.5$), and the posteriors of the random-effect degrees of freedom in D favour large values for normal pregnancies (median $20$) and stay close to the prior for abnormal ones (median $10$). The conclusions on the groups are the same in the four models. Within the models considered, the posterior of the error degrees of freedom favours heavy-tailed errors, without clear evidence of a predictive improvement, and the data do not call for heavy-tailed random intercepts, in line with \citet{DeLaCruzBranco2009}. As in the contaminated scenarios of Section~\ref{sec:sim-robust}, the error weights reduce the effective sample size per iteration by a factor of about two (between $1.7$ and $2.8$).

\section{Discussion}\label{sec:disc}

The error weights enter the convergence analysis of the Gibbs sampler for robust linear mixed models through moment assumptions and one condition, $R_G(c)<1$, which holds for Student-$t$ and slash errors with any tail parameter. The reason is that the conditional variance of each residual is controlled by its own weight, so that the residuals play the role of coordinates on which the design carries no information, the situation controlled by \ref{H2} for the random effects, and that everything concerning the null space of the random-effects design is unaffected by the error weights. For linear regression under the independence prior the sampler is uniformly ergodic (Proposition~\ref{prop:uniform}), by an argument that has no counterpart for the random effects.

Several extensions seem natural. First, the scale matrix of multivariate random effects is known up to a scalar factor, or diagonal with unknown entries when the random-effects design has full column rank. With an unknown unstructured precision matrix and a Wishart prior, the sampler keeps its three-block structure, but the proof does not carry over: the uniform bound on the conditional means in Lemma~\ref{lem:means} relies on the prior precision of the random effects being diagonal, and in directions of the null space of $Z$ the shared weight is tilted by a quadratic form in the unknown matrix that does not cancel against the conditional variance. Second, some robust models let the errors and the random effects of a subject share one weight, as in the multivariate Student-$t$ linear mixed model of \citet{Pinheiro2001}. The weight is then tilted by the residuals and the random effects of the subject jointly, and the cancellation of the error scale in Section~\ref{sec:proof-main} has to be combined with that of the random-effect scales. The argument may extend when the scales are tied, as in that model; this is left for future work. Third, our priors are proper, so that the posterior is proper under the moment condition $m_{1/2}(G_\nu)<\infty$; with an improper uniform prior on $\beta$ or improper power priors on the precisions, propriety must be established first, and the conditions of \citet{SunTsutakawaHe2001} and \citet{rao:roy:2025} for normal random effects would have to be extended to scale mixtures at both levels. Fourth, continuous priors on the tail parameters generally lead to nonconjugate updates. If these are implemented using Metropolis--Hastings steps, the results of \citet{JonesRobertsRosenthal2014} on conditional Metropolis--Hastings samplers provide a natural starting point for studying convergence.

Finally, our results are qualitative: they justify the output analysis, but give no bound on the efficiency of the sampler. In the simulation study the scale parameters mixed several times more slowly than the regression coefficients, most markedly with two observations per subject and Cauchy errors, where the two sets of weights compete for the same information; in the orthodontic application the scale of the random slopes mixed slowly in all four models, the Gaussian one included. Long runs may therefore be needed for the scales even when the regression coefficients are estimated precisely, and the Monte Carlo standard error of each monitored quantity, rather than a single multivariate summary, should be reported in applications. Quantitative bounds that track the number of observations per subject and the number of downweighted observations would be informative.

\section*{Code and data}
The code that reproduces all the results is available at \url{https://github.com/rolandodelacruz74/smnlmm-heavytails}. The orthodontic data are distributed with the R package \texttt{nlme}; the $\beta$-HCG data are available from the first author upon request.

\section*{Acknowledgements}
{\sloppy
The work of the first author was partially supported by ANID, Chile, through grants\linebreak[2] ANID/FONDECYT/\allowbreak 1260228, ANID/ANILLO/\allowbreak ACT210096 and ANID-MILENIO-\allowbreak NCN2024\_103, and by the Data Observatory Foundation, ANID Technology Center No.~DO210001. The work of the second author was partially supported by an ANID PhD scholarship.\par}

\bibliographystyle{plainnat}
\bibliography{paper3}

\begin{thebibliography}{36}
\providecommand{\natexlab}[1]{#1}
\providecommand{\url}[1]{\texttt{#1}}
\expandafter\ifx\csname urlstyle\endcsname\relax
  \providecommand{\doi}[1]{doi: #1}\else
  \providecommand{\doi}{doi: \begingroup \urlstyle{rm}\Url}\fi

\bibitem[Abrahamsen and Hobert(2017)]{abra:hobe:2017}
Tavis Abrahamsen and James~P. Hobert.
\newblock Convergence analysis of block {G}ibbs samplers for {B}ayesian linear
  mixed models with $p>{N}$.
\newblock \emph{Bernoulli}, 23\penalty0 (1):\penalty0 459--478, 2017.
\newblock \doi{10.3150/15-BEJ749}.

\bibitem[Backlund and Hobert(2020)]{back:hobe:2020}
Grant Backlund and James~P. Hobert.
\newblock A note on the convergence rate of {MCMC} for robust {B}ayesian
  multivariate linear regression with proper priors.
\newblock \emph{Computational and Mathematical Methods}, 2\penalty0
  (3):\penalty0 e1086, 2020.

\bibitem[Backlund et~al.(2021)Backlund, Hobert, Jung, and
  Khare]{back:hobe:jung:khar:2021}
Grant Backlund, James~P. Hobert, Yeun~Ji Jung, and Kshitij Khare.
\newblock A hybrid scan {G}ibbs sampler for {B}ayesian models with latent
  variables.
\newblock \emph{Statistical Science}, 36\penalty0 (3):\penalty0 379--399, 2021.
\newblock \doi{10.1214/20-STS788}.

\bibitem[Banerjee and Vats(2024)]{bane:vats:2024}
Arka Banerjee and Dootika Vats.
\newblock Multivariate strong invariance principles in {M}arkov chain {M}onte
  {C}arlo.
\newblock \emph{Electronic Journal of Statistics}, 18\penalty0 (1):\penalty0
  2450--2476, 2024.
\newblock \doi{10.1214/24-EJS2257}.

\bibitem[de~la Cruz and Branco(2009)]{DeLaCruzBranco2009}
Rolando de~la Cruz and M{\'a}rcia~D. Branco.
\newblock {Bayesian} analysis for nonlinear regression model under skewed
  errors, with application in growth curves.
\newblock \emph{Biometrical Journal}, 51\penalty0 (4):\penalty0 588--609, 2009.
\newblock \doi{10.1002/bimj.200800154}.

\bibitem[de~la Cruz and Humeniy(2026{\natexlab{a}})]{delacruz:humeniy:2026}
Rolando de~la Cruz and Nathalie Humeniy.
\newblock Geometric ergodicity of the block {G}ibbs sampler for {B}ayesian
  linear mixed models with scale mixtures of normal random effects.
\newblock arXiv:2611.05600, 2026{\natexlab{a}}.

\bibitem[de~la Cruz and Humeniy(2026{\natexlab{b}})]{delacruz:humeniy:2026b}
Rolando de~la Cruz and Nathalie Humeniy.
\newblock Geometric ergodicity of {G}ibbs samplers for linear mixed models with
  several heavy-tailed random-effect components and unknown tail parameters.
\newblock arXiv:2611.28413, 2026{\natexlab{b}}.

\bibitem[Geweke(2004)]{Geweke2004}
John Geweke.
\newblock Getting it right: joint distribution tests of posterior simulators.
\newblock \emph{Journal of the American Statistical Association}, 99:\penalty0
  799--804, 2004.

\bibitem[Hamura(2026)]{hamu:2024}
Yasuyuki Hamura.
\newblock Efficiency of {M}arkov chains for {B}ayesian linear regression models
  with heavy-tailed errors.
\newblock \emph{Journal of Multivariate Analysis}, 211:\penalty0 105506, 2026.
\newblock \doi{10.1016/j.jmva.2025.105506}.

\bibitem[Hobert et~al.(2018)Hobert, Jung, Khare, and
  Qin]{hobe:jung:khar:qin:2018}
James~P. Hobert, Yeun~Ji Jung, Kshitij Khare, and Qian Qin.
\newblock Convergence analysis of {MCMC} algorithms for {B}ayesian multivariate
  linear regression with non-{G}aussian errors.
\newblock \emph{Scandinavian Journal of Statistics}, 45\penalty0 (3):\penalty0
  513--533, 2018.
\newblock \doi{10.1111/sjos.12310}.

\bibitem[Jones(2004)]{Jones2004}
Galin~L. Jones.
\newblock On the {M}arkov chain central limit theorem.
\newblock \emph{Probability Surveys}, 1:\penalty0 299--320, 2004.

\bibitem[Jones et~al.(2014)Jones, Roberts, and
  Rosenthal]{JonesRobertsRosenthal2014}
Galin~L. Jones, Gareth~O. Roberts, and Jeffrey~S. Rosenthal.
\newblock Convergence of conditional {M}etropolis--{H}astings samplers.
\newblock \emph{Advances in Applied Probability}, 46:\penalty0 422--445, 2014.

\bibitem[Lachos et~al.(2010)Lachos, Ghosh, and Arellano-Valle]{Lachos2010}
Victor~H. Lachos, Pulak Ghosh, and Reinaldo~B. Arellano-Valle.
\newblock Likelihood based inference for skew-normal independent linear mixed
  models.
\newblock \emph{Statistica Sinica}, 20\penalty0 (1):\penalty0 303--322, 2010.

\bibitem[Lange et~al.(1989)Lange, Little, and Taylor]{Lange1989}
Kenneth~L. Lange, Roderick J.~A. Little, and Jeremy M.~G. Taylor.
\newblock Robust statistical modeling using the $t$ distribution.
\newblock \emph{Journal of the American Statistical Association}, 84\penalty0
  (408):\penalty0 881--896, 1989.
\newblock \doi{10.1080/01621459.1989.10478852}.

\bibitem[Laurent and Massart(2000)]{laur:mass:2000}
B.~Laurent and P.~Massart.
\newblock Adaptive estimation of a quadratic functional by model selection.
\newblock \emph{Annals of Statistics}, 28\penalty0 (5):\penalty0 1302--1338,
  2000.

\bibitem[Marshall and Bar{\'o}n(2000)]{MarshallBaron2000}
Guillermo Marshall and Anna~E. Bar{\'o}n.
\newblock Linear discriminant models for unbalanced longitudinal data.
\newblock \emph{Statistics in Medicine}, 19\penalty0 (15):\penalty0 1969--1981,
  2000.
\newblock \doi{10.1002/1097-0258(20000815)19:15<1969::AID-SIM515>3.0.CO;2-Y}.

\bibitem[Meyn and Tweedie(1993)]{meyn:twee:1993}
S.~P. Meyn and R.~L. Tweedie.
\newblock \emph{Markov {C}hains and {S}tochastic {S}tability}.
\newblock Springer Verlag, London, 1993.

\bibitem[O'Leary(1990)]{OLeary1990}
Dianne~P. O'Leary.
\newblock On bounds for scaled projections and pseudoinverses.
\newblock \emph{Linear Algebra and its Applications}, 132:\penalty0 115--117,
  1990.

\bibitem[Olver et~al.(2024)Olver, {Olde Daalhuis}, Lozier, Schneider, Boisvert,
  Clark, Miller, Saunders, Cohl, and McClain]{DLMF}
F.~W.~J. Olver, A.~B. {Olde Daalhuis}, D.~W. Lozier, B.~I. Schneider, R.~F.
  Boisvert, C.~W. Clark, B.~R. Miller, B.~V. Saunders, H.~S. Cohl, and M.~A.
  McClain.
\newblock {NIST} digital library of mathematical functions.
\newblock \url{https://dlmf.nist.gov/}, 2024.
\newblock Release 1.2.1 of 2024-06-15.

\bibitem[Papaspiliopoulos and Roberts(2008)]{papa:robe:2008}
Omiros Papaspiliopoulos and Gareth~O. Roberts.
\newblock Stability of the {G}ibbs sampler for {B}ayesian hierarchical models.
\newblock \emph{The Annals of Statistics}, 36\penalty0 (1):\penalty0 95--117,
  2008.
\newblock \doi{10.1214/009053607000000749}.

\bibitem[Pinheiro et~al.(2001)Pinheiro, Liu, and Wu]{Pinheiro2001}
Jos{\'e}~C. Pinheiro, Chuanhai Liu, and Ying~Nian Wu.
\newblock Efficient algorithms for robust estimation in linear mixed-effects
  models using the multivariate $t$ distribution.
\newblock \emph{Journal of Computational and Graphical Statistics}, 10\penalty0
  (2):\penalty0 249--276, 2001.
\newblock \doi{10.1198/10618600152628059}.

\bibitem[Potthoff and Roy(1964)]{PotthoffRoy1964}
Richard~F. Potthoff and S.~N. Roy.
\newblock A generalized multivariate analysis of variance model useful
  especially for growth curve problems.
\newblock \emph{Biometrika}, 51\penalty0 (3/4):\penalty0 313--326, 1964.

\bibitem[Rao and Roy(2021)]{rao:roy:2021}
Yalin Rao and Vivekananda Roy.
\newblock Block {G}ibbs samplers for logistic mixed models: convergence
  properties and a comparison with full {G}ibbs samplers.
\newblock \emph{Electronic Journal of Statistics}, 15\penalty0 (2):\penalty0
  5598--5625, 2021.
\newblock \doi{10.1214/21-EJS1930}.

\bibitem[Rao and Roy(2025)]{rao:roy:2025}
Yalin Rao and Vivekananda Roy.
\newblock Necessary and sufficient conditions for posterior propriety for
  generalized linear mixed models.
\newblock \emph{Sankhy\={a}, Series A}, 87:\penalty0 157--190, 2025.

\bibitem[Roberts and Rosenthal(2004)]{robe:rose:2004}
Gareth~O. Roberts and Jeffrey~S. Rosenthal.
\newblock General state space {M}arkov chains and {MCMC} algorithms.
\newblock \emph{Probability Surveys}, 1:\penalty0 20--71, 2004.

\bibitem[Rom{\'a}n and Hobert(2015)]{roma:hobe:2014}
Jorge~C. Rom{\'a}n and James~P. Hobert.
\newblock Geometric ergodicity of {G}ibbs samplers for {B}ayesian general
  linear mixed models with proper priors.
\newblock \emph{Linear Algebra and Its Applications}, 473:\penalty0 54--77,
  2015.

\bibitem[Rom{\'a}n and Hobert(2012)]{RomanHobert2012}
Jorge~Carlos Rom{\'a}n and James~P. Hobert.
\newblock Convergence analysis of the {G}ibbs sampler for {B}ayesian general
  linear mixed models with improper priors.
\newblock \emph{The Annals of Statistics}, 40\penalty0 (6):\penalty0
  2823--2849, 2012.
\newblock \doi{10.1214/12-AOS1052}.

\bibitem[Rosa et~al.(2003)Rosa, Padovani, and Gianola]{Rosa2003}
Guilherme J.~M. Rosa, Carlos~R. Padovani, and Daniel Gianola.
\newblock Robust linear mixed models with normal/independent distributions and
  {Bayesian} {MCMC} implementation.
\newblock \emph{Biometrical Journal}, 45\penalty0 (5):\penalty0 573--590, 2003.
\newblock \doi{10.1002/bimj.200390034}.

\bibitem[Roy and Hobert(2010)]{RoyHobert2010}
Vivekananda Roy and James~P. Hobert.
\newblock On {M}onte {C}arlo methods for {B}ayesian multivariate regression
  models with heavy-tailed errors.
\newblock \emph{Journal of Multivariate Analysis}, 101\penalty0 (5):\penalty0
  1190--1202, 2010.

\bibitem[Stewart(1989)]{Stewart1989}
G.~W. Stewart.
\newblock On scaled projections and pseudoinverses.
\newblock \emph{Linear Algebra and its Applications}, 112:\penalty0 189--193,
  1989.

\bibitem[Sun et~al.(2001)Sun, Tsutakawa, and He]{SunTsutakawaHe2001}
Dongchu Sun, Robert~K. Tsutakawa, and Zhuoqiong He.
\newblock Propriety of posteriors with improper priors in hierarchical linear
  mixed models.
\newblock \emph{Statistica Sinica}, 11\penalty0 (1):\penalty0 77--95, 2001.

\bibitem[Tierney(1994)]{tier:1994}
Luke Tierney.
\newblock Markov chains for exploring posterior distributions (with
  discussion).
\newblock \emph{Annals of Statistics}, 22:\penalty0 1701--1762, 1994.

\bibitem[Vats et~al.(2019)Vats, Flegal, and Jones]{vats:fleg:jone:2019}
Dootika Vats, J.~M. Flegal, and Galin~L. Jones.
\newblock Multivariate output analysis for {M}arkov chain {M}onte {C}arlo.
\newblock \emph{Biometrika}, 106\penalty0 (2):\penalty0 321--337, 2019.
\newblock \doi{10.1093/biomet/asz002}.

\bibitem[Vehtari et~al.(2017)Vehtari, Gelman, and
  Gabry]{vehtari:gelman:gabry:2017}
Aki Vehtari, Andrew Gelman, and Jonah Gabry.
\newblock Practical {B}ayesian model evaluation using leave-one-out
  cross-validation and {WAIC}.
\newblock \emph{Statistics and Computing}, 27\penalty0 (5):\penalty0
  1413--1432, 2017.

\bibitem[Wang and Roy(2018{\natexlab{a}})]{wang:roy:2018a}
Xin Wang and Vivekananda Roy.
\newblock Analysis of the {P}\'olya-{G}amma block {G}ibbs sampler for
  {B}ayesian logistic linear mixed models.
\newblock \emph{Statistics \& Probability Letters}, 137:\penalty0 251--256,
  2018{\natexlab{a}}.
\newblock \doi{10.1016/j.spl.2018.02.003}.

\bibitem[Wang and Roy(2018{\natexlab{b}})]{wang:roy:2018b}
Xin Wang and Vivekananda Roy.
\newblock Convergence analysis of the block {G}ibbs sampler for {B}ayesian
  probit linear mixed models with improper priors.
\newblock \emph{Electronic Journal of Statistics}, 12\penalty0 (2):\penalty0
  4412--4439, 2018{\natexlab{b}}.
\newblock \doi{10.1214/18-EJS1506}.

\end{thebibliography}

\appendix

\section{Proof of Lemma~\ref{lem:topology}}\label{app:topology}

Let $P_m$ be the kernel of the marginal chain, $P_\Phi$ that of $\Phi$, $\pi$ the posterior and $\pi_m$ its marginal for $(\omega,\eta,\theta)$. Fix $\nu^\circ\in\cD_e$ and, for each block, $d_b^\circ\in\cD_{g(b)}$; let $\bar G=G_{\nu^\circ}$, $\bar H_b=H_{b,d_b^\circ}$, and, by \ref{A0}, let $h_{e,\nu}=dG_\nu/d\bar G$ and $h_{b,d}=dH_{b,d}/d\bar H_b$, which are positive almost everywhere. Let $\varphi=\bar G^{\otimes N}\otimes\bigotimes_b\bar H_b\otimes\mathrm{Leb}_{p+q}$.

\emph{Harris ergodicity.} Each step of Algorithm~\ref{alg:gibbs} draws a block from its full conditional, so $\pi$ is invariant for $P_\Phi$ and $\pi_m$ for $P_m$. Starting from $x'=(\omega',\eta',\theta')$, one step of the marginal chain draws $\lambda\sim\pi(\lambda\mid x')$, then $(\nu,\omega)$ and $(d,\eta)$ given $(\lambda,\theta')$, then $\theta\sim\pi(\theta\mid\lambda,\omega,\eta)$. Summing over the tail parameters, the law of $\omega$ given $(\lambda,\theta')$ has density with respect to $\bar G^{\otimes N}$
\[
g_e(\omega\mid\lambda,\theta')=\sum_{\nu\in\cD_e}\pi(\nu\mid\lambda,\theta')\prod_{j=1}^N\frac{h_{e,\nu}(\omega_j)\,\omega_j^{1/2}e^{-s_j'\omega_j}}{\cZ^{(1)}_{G_\nu}(s_j')},\qquad s_j'=\tfrac12\lambda_er_j'^2,
\]
and that of $\eta$ has density $g_u(\eta\mid\lambda,\theta')$ with respect to $\bigotimes_b\bar H_b$, of the same form with factors $h_{b,d}(\eta_b)\eta_b^{n_b/2}e^{-s_b'\eta_b}/\cZ^{(n_b)}_{H_{b,d}}(s_b')$, $s_b'=\frac12\sum_{i\in b}\lambda_{k(i)}u_i'^2$, grouped by tail groups. Hence $P_m$ has the density
\[
f_m(x\mid x')=\int\pi(\theta\mid\lambda,\omega,\eta)\,g_e(\omega\mid\lambda,\theta')\,g_u(\eta\mid\lambda,\theta')\,\pi(\lambda\mid x')\,d\lambda
\]
with respect to $\varphi$, which is positive $\varphi$-almost everywhere because every factor is. Thus $P_m(x',A)>0$ whenever $\varphi(A)>0$, so the chain is $\varphi$-irreducible. It is aperiodic: if $D_1,\dots,D_\varpi$, $\varpi\ge2$, were a cycle of the chain, then $P_m(x',D_1)=1$ for $x'\in D_\varpi$, so $\varphi(D_1)>0$ by the absolute continuity of $P_m(x',\cdot)$ with respect to $\varphi$; but then $P_m(x',D_1)>0$ for every $x'$, in particular for $x'\in D_1$, where $P_m(x',D_2)=1$ and $D_1\cap D_2=\emptyset$, a contradiction. Let $\mu=\mathrm{Leb}_{K+1}\otimes\#\otimes\varphi$, where $\#$ is counting measure on $\cD_e\times\prod_g\cD_g$. The posterior has a density with respect to $\mu$ that contains the factors $\prod_jh_{e,\nu}(\omega_j)\prod_bh_{b,d_{g(b)}}(\eta_b)$ and is positive $\mu$-almost everywhere by \ref{A0}, because $\pi_e$ and the $\pi_g$ charge every point; hence $\pi$ is equivalent to $\mu$ and $\pi_m$ is equivalent to $\varphi$. Hence $P_m(x',\cdot)\ll\pi_m$ for every $x'$, and Corollary~1 of \citet{tier:1994} gives Harris recurrence; with the invariant probability $\pi_m$, the marginal chain is Harris ergodic. For $\Phi$, one sweep from $x$ has the density $\pi(\lambda\mid\omega',\eta',\theta')\,\pi(\nu,\omega\mid\lambda,\theta')\,\pi(d,\eta\mid\lambda,\theta')\,\pi(\theta\mid\lambda,\omega,\eta)$ with respect to $\mu$, which is positive $\mu$-almost everywhere. Hence $P_\Phi(x,\cdot)$ is equivalent to $\mu$ and to $\pi$ for every $x$. The arguments used for the marginal chain then give $\mu$-irreducibility and aperiodicity of $\Phi$, and Corollary~1 of \citet{tier:1994} gives its Harris recurrence.

\emph{Compact sets are petite.} We show that $f_m(x\mid x')$ is continuous in $x'$ for $\varphi$-almost every $x$. Fix a destination $x=(\omega,\eta,\theta)$ with $\omega_j\in\mathsf S_e$, $\eta_b\in\mathsf S_b$ and $h_{e,\nu}(\omega_j)$, $h_{b,d}(\eta_b)$ finite for all indices, which holds for $\varphi$-almost every $x$. The normal density $\pi(\theta\mid\lambda,\omega,\eta)$ is at most $(2\pi)^{-(p+q)/2}\det(P)^{1/2}$, which is bounded by a polynomial in $\lambda$ because the precision $P$ is affine in $\lambda$ for fixed $(\omega,\eta)$. The gamma densities $\pi(\lambda\mid x')$ are continuous in $x'$, with rates at least $b_e$ and $b_k$ and bounded above on compact sets. The probabilities $\pi(\nu\mid\lambda,\theta')$ and $\pi(d_g\mid\lambda,\theta')$ lie in $[0,1]$ and are continuous in $(\lambda,\theta')$, since the normalizing functions are continuous and positive. For the tilted factors, let $\delta>0$. Since $\omega_j$ lies in the support of $G_\nu$, $\cZ^{(1)}_{G_\nu}(s)\ge e^{-s(\omega_j+\delta)}\int_{(0,\omega_j+\delta)}t^{1/2}G_\nu(dt)$ with a positive integral, so each error factor is at most $C_\delta(\omega_j)e^{\delta s_j'}$, where $C_\delta(\omega_j)$ is a maximum over the finite set $\cD_e$ and does not depend on $(\lambda,x')$; similarly each block factor is at most $C_\delta(\eta_b)e^{\delta s_b'}$. On a neighbourhood of $x'$ on which $|r_j'|\le\bar r$ and $|u_i'|\le\bar u$ for all $j$ and $i$, the product of the tilted factors is therefore at most a constant times $\exp\{\frac12\delta(N\bar r^2\lambda_e+\bar u^2\sum_kq_k\lambda_k)\}$. Choose $\delta$ with $\delta N\bar r^2<b_e$ and $\delta\bar u^2q_k<b_k$ for every $k$, and write $\lambda_0=\lambda_e$, $b_0=b_e$, $a_0^\star=a_e+\frac N2$ and $a_k^\star=a_k+\frac{q_k}2$, $k=1,\dots,K$. The full conditional of $\lambda_k$ is $\Ga(a_k^\star,\beta_k')$, with a rate $\beta_k'$ that is at least $b_k$ and, on a compact neighbourhood of $x'$, at most some $\bar\beta_k<\infty$, so its density is at most $\bar\beta_k^{a_k^\star}\Gamma(a_k^\star)^{-1}\lambda_k^{a_k^\star-1}e^{-b_k\lambda_k}$. Since $\pi(\theta\mid\lambda,\omega,\eta)\le C(1+\sum_{k=0}^K\lambda_k)^m$ for some $C$ and $m$ depending on the destination $x$, the integrand of $f_m(x\mid x')$ is dominated, uniformly on that neighbourhood, by
\[
C'\Big(1+\sum_{k=0}^K\lambda_k\Big)^m\prod_{k=0}^K\lambda_k^{a_k^\star-1}\exp\Big(-\frac12\sum_{k=0}^Kb_k\lambda_k\Big),
\]
which is integrable over $\R_+^{K+1}$ because every exponent $a_k^\star-1$ is larger than $-1$ and the tails decay exponentially. By dominated convergence $f_m(x\mid\cdot)$ is continuous for $\varphi$-almost every $x$, and by Scheff\'e's lemma $x'\mapsto P_m(x',\cdot)$ is continuous in total variation, so the chain is strong Feller and in particular weak Feller. The space $\mathsf X$ is a closed subset of $\R_+^{N+|\cB|}\times\R^{p+q}$, since the supports are closed in $\R_+$, hence locally compact and separable, and the support of $\varphi$ is $\mathsf X$. Theorems~6.2.9 and~6.2.5 of \citet{meyn:twee:1993} show that the chain is a T-chain and that every compact set is petite.

\emph{Transfer to $\Phi$.} The state $\Phi^{(n+1)}$ is obtained from $(\omega^{(n)},\eta^{(n)},\theta^{(n)})$ by a fixed kernel $R$ with $\pi_mR=\pi$. Since a Markov kernel does not increase total variation distance, $\norm{P_\Phi^{n+1}(x,\cdot)-\pi}_{\mathrm{TV}}\le\norm{P_m^n((\omega,\eta,\theta),\cdot)-\pi_m}_{\mathrm{TV}}$ for $x=(\lambda,\nu,\omega,d,\eta,\theta)$ and $n\ge0$. If the right-hand side is at most $C_m(\omega,\eta,\theta)\rho^n$, then $\norm{P_\Phi^{n}(x,\cdot)-\pi}_{\mathrm{TV}}\le\max\{1,C_m(\omega,\eta,\theta)/\rho\}\rho^n$ for every $n\ge0$. \qed

\section{Verification of the implementation}\label{app:code}

The sampler is implemented in Python in two versions, both of which draw each tail parameter jointly with its weights as in Algorithm~\ref{alg:gibbs}. The first, for weights of size one, is used in Section~\ref{sec:sim-robust}, in the first six configurations of Section~\ref{sec:sim-mcse} and in Section~\ref{sec:bhcg}; it draws $\theta$ through the Schur complement of the block of $\beta$ when every row of $Z$ has one non-zero entry, as for random intercepts. The second, for shared weights, is used in the seventh configuration of Section~\ref{sec:sim-mcse} and in Section~\ref{sec:ortho}; it allows blocks that span several components and draws $\theta$ through a Cholesky factorization of $P$. The normalizing functions $\cZ^{(n)}_H$ were compared with adaptive quadrature (largest absolute error in $\log\cZ$ below $10^{-12}$), and the joint draw of a tail parameter and its weights was compared with the exact conditional law on the grid.

We ran the joint distribution test of \citet{Geweke2004}, which compares the successive-conditional simulator, alternating one sweep of the sampler given $y$ with a draw of $y$ given the parameters, with independent draws from the prior; the two must have the same marginal law of the parameters. For the first implementation we used $N=9$ observations on four subjects in three configurations: Student-$t$ random effects with $3$ degrees of freedom and contaminated normal errors; slash random effects with parameter unknown on $\{0.8,1.5,3\}$ and Student-$t$ errors with degrees of freedom unknown on $\{2.5,5,10\}$; and the same with the slash grid $\{1.5,3,6\}$, which excludes values below one. With $200{,}000$ draws and $8$, $10$ and $10$ monitored quantities ($\beta$, fractional moments of two random effects, $\lambda_e$, the random-effect scale, $\log\eta_1$, $\log\omega_1$ and, where unknown, the tail parameters), the largest standardized difference was $2.56$, $1.83$ and $1.83$ in absolute value. For the second implementation we used random intercepts and slopes for four subjects, a weight shared by the intercept and the slope of each subject with two scale components, and the degrees of freedom of the random effects unknown on $\{1.5,3,6\}$, in two configurations: three observations per subject and Student-$t$ errors with degrees of freedom unknown on $\{2.5,5,10\}$; and normal errors with one subject observed once, so that $Z$ is rank deficient. The priors were $\beta\sim\N_2(0,I)$ and $\Ga(3,2)$ for all precisions. With $300{,}000$ draws and $11$ and $9$ monitored quantities ($\beta$, the three precisions, $\log\eta_1$, $|u_1|^{1/2}$, $|u_2|^{1/2}$, the tail parameters and, with heavy-tailed errors, $\log\omega_1$), the largest standardized difference was $1.50$ and $1.16$. Standard errors of the successive-conditional means were computed by batch means. Since the largest of $8$ to $11$ approximately standard normal statistics is expected to exceed $2$ in absolute value with appreciable probability, these values are compatible with a correct implementation.

\end{document}